\documentclass[11pt,a4paper]{article}
\usepackage[a4paper]{geometry}
\usepackage{amssymb,latexsym,amsmath,amsfonts,amsthm,enumerate}
\usepackage{graphicx}
\usepackage{hyperref}
\usepackage{color}
\usepackage[title,titletoc]{appendix}
\usepackage{ulem}
\usepackage{enumitem}
\usepackage{authblk}

\usepackage{listingsutf8}

\def\Im {\mathop{\rm Im}\nolimits}
\def\arg {\mathop{\rm arg}\nolimits}
\def\Re {\mathop{\rm Re}\nolimits}

\def\Ai {{\rm Ai}}

\def\Be {{\rm Be}}

\def\tr {{\rm tr}}

\newtheorem{pro}{{Proposition}}
\newtheorem{rem}{{Remark}}

\newtheorem{thm}{{Theorem}}

\newtheorem{rhp}{RH problem} 

\numberwithin{equation}{section}

\begin{document}

\title{{Asymptotics of the finite-temperature Bessel kernel determinant}}

\author[1]{Yu Huang}
\author[2]{Shuai-Xia Xu}
\author[3]{Yu-Qiu Zhao}
\affil[1]{School of Mathematics, Sun Yat-sen University, Guangzhou, 510275, China}
\affil[2]{Institut Franco-Chinois de l'Energie Nucl\'{e}aire, Sun Yat-sen University, Guangzhou, 510275, China. }
\affil[3]{School of Science, Sun Yat-sen University, Shenzhen, 518107, China}

\date{}

\maketitle

\noindent \hrule width 6.27in \vskip .3cm

\noindent {\bf{Abstract}}
In this paper, we study the asymptotics of the Fredholm determinant $F_{\sigma}(x,t)$ of the finite-temperature deformation of the Bessel kernel. This determinant represents the probability that no particles lie in an interval in the edge scaling limit of the finite-temperature fermion system. The logarithmic derivative of the Fredholm determinant, which we denote by $u_{\sigma}(x,t)$, satisfies an integrable PDE. We derive the large gap asymptotics of $F_{\sigma}(x,t)$ at finite temperature. Moreover, we obtain the asymptotics of $u_{\sigma}(x,t)$ in several different regimes in the $(x,t)$-plane.
In the transition regime, we observe a phase transition which is characterized by solutions of the Jimbo-Miwa-Okamoto $\sigma$-form of the second Painlev\'e equation.

\vskip .5cm


\vskip .3cm

\noindent \hrule width 6.27in\vskip 1.3cm

\tableofcontents

\section{Introduction and statement of results}
The Bessel point process  is one of the canonical universal point processes in random matrix theory. It describes the limiting eigenvalue distribution near the hard edge for a broad class of unitary-invariant random matrix ensembles, including the classical Laguerre and Jacobi unitary ensembles \cite{K}. Beyond random matrices, it also arises in numerous other models, such as non-interacting fermions  \cite{LLMS} and non-intersecting squared Bessel paths \cite{KMW}.
This process is a determinantal point process with the correlation kernel  given by the classical Bessel kernel
\begin{equation}\label{KBe}
  K_{\Be}(\lambda,\mu) = \frac{J_{\alpha}(\sqrt{\lambda})\sqrt{\mu}J_{\alpha}'(\sqrt{\mu})-\sqrt{\lambda}J_{\alpha}'(\sqrt{\lambda})J_{\alpha}(\sqrt{\mu})}{2(\lambda-\mu)}, \quad \lambda,\mu>0,\quad \alpha>-1,
\end{equation}
where $J_{\alpha}(z)$ is the Bessel function of the first kind \cite{O, Du}.

According to the general theory of  determinantal point process \cite{B}, the distribution of the smallest particle in the Bessel process can be given by the Fredholm determinant of the Bessel kernel
\begin{equation}\label{Besseldet}
  F(s) = \det (I-\mathcal{K}_{\Be,s}).
\end{equation}
Here, $\mathcal{K}_{\Be,s}$ is the integral operator acting on $L^{2}(0,s)$ with the Bessel kernel \eqref{KBe}.
In the celebrated work of Tracy and Widom \cite{TW}, it was shown that this determinant admits the following integral expression:
\begin{equation}\label{Beint}
  F(s) = \exp\left(-\int_{0}^{s}\frac{\sigma_{III}(\tau)}{\tau}\,d\tau\right),
\end{equation}
where $\sigma_{III}(s)$ satisfies the Jimbo-Miwa-Okamoto $\sigma$-form of the third Painlev\'e equation (see \cite{J, TW})
\begin{equation}\label{P3sigmaeq}
  s^{2}\sigma_{III}''^{2} + \sigma_{III}'(\sigma_{III}-s\sigma_{III}')(4\sigma_{III}'-1) - \alpha^{2}\sigma_{III}'^{2} = 0
\end{equation}
with the boundary conditions
\begin{equation}\label{P3boundary1}
  \sigma_{III}(s) = \frac{s}{4} - \frac{\alpha}{2}\sqrt{s} + \frac{\alpha^{2}}{4} + O(s^{-\frac{1}{2}}), \quad s\to +\infty
\end{equation}
and
\begin{equation}\label{P3boundary2}
  \sigma_{III}(s) = \frac{1}{4^{1+\alpha}\Gamma(1+\alpha)\Gamma(2+\alpha)}s^{1+\alpha} + O(s^{2+\alpha}) + O(s^{2+2\alpha}), \quad s\to 0^{+}.
\end{equation}
Furthermore, they derived the large gap asymptotic expansion of $F(s)$:
\begin{equation}\label{lgBe}
  \ln F(s) = -\frac{s}{4} + \alpha\sqrt{s} -\frac{\alpha^{2}}{4}\ln s + c_0 + o(1),\quad s\to +\infty,
\end{equation}
where the constant $c_0$ was conjectured to be $c_0=\ln\frac{G(1+\alpha)}{(2\pi)^{\alpha/2}}$. Here, $G$ denotes the Barnes $G$-function. This conjecture was proved rigorously later in \cite{DKV, E}.  The  large gap asymptotics of the  Bessel determinants with any given number of jump  type singularities have been considered in   \cite{BCL, C}. The large gap asymptotics for a generalized Bessel-determinant with root- and jump-type singularities has been considered recently in \cite{WX}. The large gap asymptotics of the other universal point processes have also attracted much attention \cite{ChC, CM, DXZ, DXZ2, DYZ, DZh, DuXZ, XD, XZZ,YZ}.

In this paper, we consider the finite-temperature generalization of the Bessel kernel
\begin{equation}\label{FTBessel}
  K_{\sigma}(\lambda,\mu,t) = \frac{1}{4}\int_{0}^{+\infty}\sigma(\rho,t)J_{\alpha}(\sqrt{\rho \lambda})J_{\alpha}(\sqrt{\rho\mu})\,d\rho,
\end{equation}
where $\lambda,\mu>0$, $\alpha>-1$ and the Fermi distribution
\begin{equation} \label{defsigma}
  \sigma(z,t)=\frac{1}{1+e^{z-t}}.
\end{equation}
The parameter $t$ is proportional to the inverse temperature. This kernel arises in the study of the system of one-dimensional noninteracting fermions confined in certain hard-edge potential at finite temperature \cite{LLMS}.
It was shown that the finite-temperature correlation kernel near the hard edge is given by
\begin{equation}\label{2018kernel}
  K_{t}(\lambda,\mu) = \sqrt{\lambda\mu}\int_{0}^{+\infty}\frac{v}{1+e^{t(v^{2}-1)}}J_{\alpha}(v\lambda)J_{\alpha}(v\mu)\,dv.
\end{equation}
Via a change of variables, this kernel is related to the kernel \eqref{FTBessel} as follows:
\begin{equation}\label{kernelre}
  K_{t}(\lambda,\mu) = 2\frac{\sqrt{\lambda\mu}}{t}K_{\sigma}\left(\frac{\lambda^{2}}{t},\frac{\mu^{2}}{t},t\right),\quad t>0.
\end{equation}
We also mention that as the temperature tends to zero, i.e. $t\to +\infty$, the kernel \eqref{FTBessel}, after proper scaling, degenerates to the Bessel kernel \eqref{KBe}. To verify this, we first observe from \eqref{defsigma} that
\begin{equation}\label{sigmaas}
  \sigma(tz,t) \to \chi _{(-\infty,1)}(z), \quad t\to +\infty,
\end{equation}
where $\chi_{(a,b)}$ denotes the characteristic function of the interval $(a,b)$. Note that the Bessel kernel \eqref{KBe} admits the following integral representation (see, for example, \cite[(2.2)]{R}):
\begin{equation}\label{KBeint}
  K_{\Be}(\lambda,\mu) = \frac{1}{4}\int_{0}^{1}J_{\alpha}(\sqrt{\rho \lambda})J_{\alpha}(\sqrt{\rho\mu})\,d\rho.
\end{equation}
Therefore, it follows from \eqref{FTBessel}, \eqref{sigmaas} and \eqref{KBeint} that
\begin{equation}\label{kerneldegen}
  \frac{1}{t}K_{\sigma}(\frac{\lambda}{t},\frac{\mu}{t},t) \to K_{\Be}(\lambda,\mu),\quad t\to +\infty.
\end{equation}

Similar to \eqref{Besseldet}, the gap probability of finding no particles in the interval $(0,x^{2})$ in the finite-temperature deformation of the Bessel process is given by
\begin{equation}\label{defFsigma}
  F_{\sigma}(x,t) = \det (I-\mathcal{K}_{\sigma,x^{2}}),
\end{equation}
where $\mathcal{K}_{\sigma,x^{2}}$ is the integral operator acting on $L^{2}(0,x^{2})$ with the kernel \eqref{FTBessel}.
Particularly, this describes the probability that no fermions after proper scaling lie in the interval $(0,x^{2})$ at finite temperature \cite{LLMS}.
Recently, it was shown in \cite{R} that the function
\begin{equation}\label{defu}
  u_{\sigma}(x,t) = -\partial _{x}\ln F_{\sigma}(x,t) - \frac{xt}{2} - \frac{4\alpha^{2}-1}{8x}
\end{equation}
satisfies the following integrable PDE
\begin{equation}\label{PDE}
  (2u_{x}+t)u_{t}^{2} + \frac{1}{4}u_{xt}^{2} - \frac{1}{2}u_{xxt}u_{t} = \frac{\alpha^{2}}{4}.
\end{equation}
The asymptotics of $u_{\sigma}(x,t)$ as $x\to 0^{+}$ were also derived \cite[Theorem 1.7]{R}.
Furthermore, the author of \cite{R} established an identity relating
the determinant \eqref{defFsigma} to the solution of the integro-differential Painlev\'e V equation,
in analogy with how the finite-temperature Airy kernel determinants connect to the integro-differential Painlev\'e II equation \cite{ACQ, CCR}.
We also note that the results in \cite{R} are shown to be valid for a significantly broader class of weight function than the Fermi distribution \eqref{defsigma}.

Recently, the study of the finite-temperature generalization of the classical Fredholm determinants has attracted great interest. The integrable structures of finite-temperature Airy, sine and Bessel kernel determinants were studied in \cite{ACQ, CCR,  CT, IIKS, R}. Notably,  the deformed Airy kernel Fredholm determinants were used to construct a large family of solutions to the KdV equation in \cite{CCR}, and to characterize the narrow wedge solution of the Kardar-Parisi-Zhang equation in \cite{ACQ,CC}. The asymptotics of the finite-temperature Airy and sine kernel determinants have been  investigated quite recently in \cite{CC, CCR, CCR2, X}.

In  this paper, we study the large gap asymptotics of the finite-temperature deformation of the Bessel kernel determinant $F_{\sigma}(x,t)$ \eqref{defFsigma} by using the Riemann-Hilbert method developed by Deift and Zhou \cite{DZ}. We also derive the asymptotic approximations for the corresponding solution $u_{\sigma}(x,t)$ \eqref{defu} of the integrable PDE \eqref{PDE} in several different regimes in the $(x,t)$-plane.
The main results are stated in the following section.

\subsection{Statement of results}\label{sec:results}
\begin{figure}[h]
  \centering
  \includegraphics[width=0.6\textwidth]{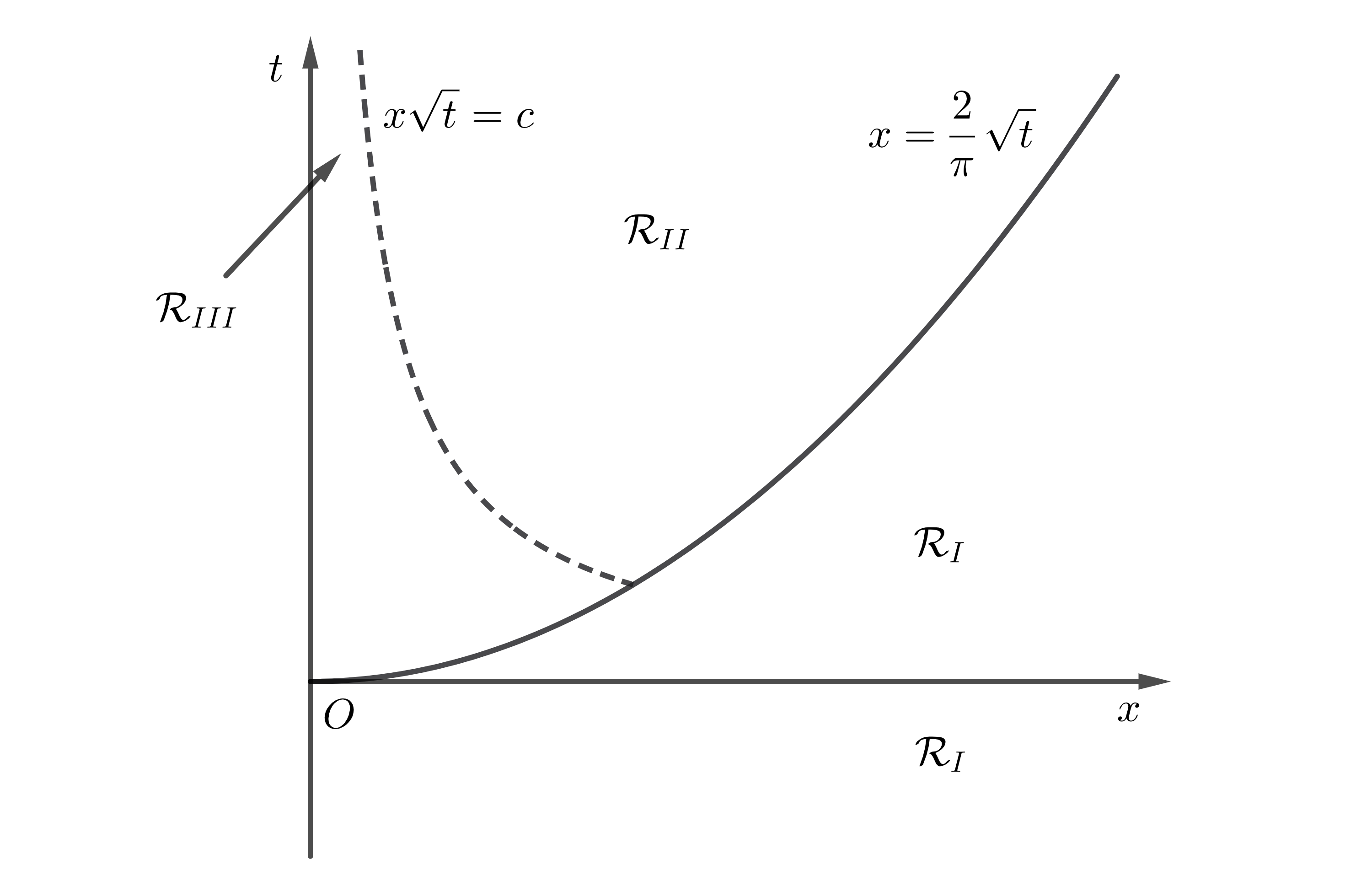}
  \caption{The asymptotic regimes in the $(x,t)$ plane\label{regime}}
\end{figure}

We obtain the large gap asymptotics of the finite-temperature Bessel kernel determinant $F_{\sigma}(x,t)$ defined in \eqref{defFsigma}.
In the zero-temperature limit $t\to\infty$, we show that, after appropriate scaling, this determinant reduces to the classical  Bessel kernel determinant \eqref{Besseldet}. Furthermore, we derive the asymptotic behavior of the associated solution $u_{\sigma}(x,t)$ defined in \eqref{defu}
of the PDE \eqref{PDE} in several different regimes in the $(x,t)$-plane as $x$ or $t$ tends to infinity. The regimes are illustrated in Figure \ref{regime}.

Our first result is the large gap asymptotics of the finite-temperature Bessel kernel determinant $F_{\sigma}(x,t)$ as $x\to +\infty$.

\begin{thm}\label{thm1}
  $($Large gap asymptotics of $F_{\sigma}(x,t))$ As $x\to +\infty$, we have
  \begin{equation}\label{thm1lxlnF}
    \ln F_{\sigma}(x,t) = -\frac{x}{\pi}\int_{0}^{+\infty}\sqrt{z}\sigma(z,t)\,dz + c_{0}(t) + \frac{\alpha}{2}\ln(1+e^{t}) + O\left(\frac{1}{x}\right),
  \end{equation}
  where $\sigma(z,t)$ is defined in \eqref{defsigma}, and
  \begin{equation}\label{defc0t}
    c_{0}(t) = \frac{1}{4\pi^{2}}\int_{-\infty}^{t}\left(\int_{0}^{+\infty}\sigma(z,\tau)\frac{dz}{\sqrt{z}}\right)^{2}\,d\tau.
  \end{equation}
  The error term is uniform for $t\leqslant M$ with any constant $M>0$.
\end{thm}

\begin{rem}
  By setting $x=\sqrt{s}$ in \eqref{defFsigma}, the determinant $ F_{\sigma}(x,t)$
 describes  the smallest particle distribution of the finite-temperature deformation of the Bessel process,  that is the gap probability of finding no particles in the interval $(0,s)$.  We observe that the leading term in the large gap asymptotics of the Bessel process at finite temperature is of order $\sqrt{s}$ with a coefficient determined by the Fermi distribution. In contrast, at zero temperature, the corresponding asymptotic behavior, which is given in \eqref{lgBe}, exhibits  a different leading term of order $s$.
\end{rem}

\begin{rem}
  For fixed $t\in\mathbb{R}$, the authors in \cite{BE} derived by using operator theory that as $x\to +\infty$,
  \begin{equation}\label{fixedtlnF}
    \ln F_{\sigma}(x,t) = -\frac{x}{\pi}\int_{0}^{+\infty}\sqrt{z}\sigma(z,t)\,dz + H(t) + \frac{\alpha}{2}\ln(1+e^{t}) + o(1),
  \end{equation}
  with
  \begin{equation}
    H(t) = \frac{1}{2\pi^{2}}\int_{0}^{+\infty}\tau\left(\int_{0}^{+\infty}\cos(\tau z)\ln(1+e^{t-z^{2}})\,dz\right)^{2}\,d\tau.
  \end{equation}
Our result \eqref{thm1lxlnF} is consistent with \eqref{fixedtlnF}. To show this,  we only need to verify $H(t)=c_0(t)$. For this purpose, we
   compute the derivative of $H(t)$:
  \begin{equation}
    H'(t) = \frac{1}{\pi^{2}}\int_{0}^{+\infty}\tau\left(\int_{0}^{+\infty}\cos(\tau z)\sigma(z^{2},t)\,dz\right)\left(\int_{0}^{+\infty}\cos(\tau z)\ln(1+e^{t-z^{2}})\,dz\right)\,d\tau.
  \end{equation}
  Applying integration by parts to the second integral within the integrand, we have
  \begin{equation}
    \begin{aligned}
      H'(t) &= \frac{2}{\pi^{2}}\int_{0}^{+\infty}\left(\int_{0}^{+\infty}\cos(\tau z)\sigma(z^{2},t)\,dz\right)\left(\int_{0}^{+\infty}z \sin(\tau z)\sigma(z^{2},t)\,dz\right)\,d\tau     \\
      &= -\frac{2}{\pi^{2}}\int_{0}^{+\infty}\left(\int_{0}^{+\infty}\cos(\tau z)\sigma(z^{2},t)\,dz\right)\frac{d}{d\tau}\left(\int_{0}^{+\infty}\cos(\tau z)\sigma(z^{2},t)\,dz\right)\,d\tau    \\
      &= -\frac{1}{\pi^{2}}\left(\int_{0}^{+\infty}\cos(\tau z)\sigma(z^{2},t)\,dz\right)^{2}\Bigg|_{0}^{+\infty}.
    \end{aligned}
  \end{equation}
  Hence, by Riemann-Lebesgue lemma, we derive
  \begin{equation}
    H'(t) = \frac{1}{\pi^{2}}\left(\int_{0}^{+\infty}\sigma(z^{2},t)\,dz\right)^{2} = c_{0}'(t).
  \end{equation}
  Since $H(-\infty) = c_{0}(-\infty) = 0$, we obtain $H(t) = c_{0}(t)$.
\end{rem}

As $t\to +\infty$ and $x\to 0$ such that $x^{2}t$ is bounded, the kernel \eqref{FTBessel} degenerates to the Bessel kernel \eqref{KBe} in the way specified in \eqref{kerneldegen}. In the following theorem we show that the determinant $F_{\sigma}(x,t)$ degenerates to the classical Bessel determinant \eqref{Besseldet} in this regime.

\begin{thm}\label{thm2}
  $($Reduction of $F_{\sigma}(x,t)$ to the Bessel determinant at zero temperature$)$ As $t\to +\infty$ and  $x\to 0^{+}$ such that $x^{2}t$ is bounded, we have
  \begin{equation}\label{lnFassmallx}
    \ln F_{\sigma}(x,t) = -\int_{0}^{x^{2}t}\frac{\sigma_{III}(\tau)}{\tau}\,d\tau + O\left(xt^{-\frac{3}{2}}\right),
  \end{equation}
  or equivalently,
  \begin{equation}\label{lnFassmallxKBe}
    \ln F_{\sigma}(x,t) = \ln \det(I-\mathcal{K}_{\Be ,x^{2}t}) + O\left(xt^{-\frac{3}{2}}\right),
  \end{equation}
  where $\mathcal{K}_{\Be ,x^{2}t}$ is the integral operator acting on $L^{2}(0,x^{2}t)$ with the Bessel kernel \eqref{KBe}, and $\sigma_{III}(s)$ solves the $\sigma$-form of the third Painlev\'e equation \eqref{P3sigmaeq} with the boundary conditions \eqref{P3boundary1} and \eqref{P3boundary2}.
\end{thm}

Our next result is on the asymptotics of the solution $u_{\sigma}(x,t)$ in \eqref{defu} to the PDE \eqref{PDE}.
For this purpose, we need to introduce a family of solutions to the Jimbo-Miwa-Okamoto $\sigma$-form of the second Painlev\'e equation (see \cite{F, IKO,IKO2,WXZ})
\begin{equation}\label{P2sigmaeq}
  (\sigma_{II}'')^{2} + 4(\sigma_{II}')^{3} -4s(\sigma_{II}')^{2} + 4\sigma_{II}'\sigma_{II} - \alpha^{2} = 0
\end{equation}
with the boundary conditions
\begin{equation}\label{P2boundary1}
  \sigma_{II}(s) = -\alpha\sqrt{s} + O\left(\frac{1}{s}\right),\quad s\to +\infty
\end{equation}
and
\begin{equation}\label{P2boundary2}
  \sigma_{II}(s) = \frac{s^{2}}{4} + \frac{4\alpha^{2}-1}{8s} + O(s^{-\frac{5}{2}}),\quad s\to -\infty.
\end{equation}
This family of solutions is corresponding to the Hamiltonian associated with the Hastings-McLeod solutions to the Painlev\'e II equation \cite{CKV, DXZ2020, WXZ}.

\begin{thm}\label{thm3}
  We have the following asymptotic expansions.
  \begin{itemize}
    \item[\rm (1)] (Asymptotics of $u_{\sigma}(x,t)$ in $\mathcal{R}_{I}$) As $x\to +\infty$,
    \begin{equation}\label{largexu}
      u_{\sigma}(x,t) = -\frac{1}{2}xt + \frac{1}{\pi}\int_{0}^{+\infty}\sqrt{z}\sigma(z,t)\,dz + O\left(\frac{1}{x}\right),
    \end{equation}
    with $\sigma(z,t)$ defined in \eqref{defsigma}.
    The error term is uniform for $t\leqslant cx^{2}$ with any constant $c\in(0,\frac{\pi^{2}}{4})$.

    \item[\rm (2)] (Asymptotics of $u_{\sigma}(x,t)$ in $\mathcal{R}_{II}$) As $x\to +\infty$ and $t\to +\infty$,
    \begin{equation}\label{largetu}
      u_{\sigma}(x,t) = -\frac{\pi^{2}}{24}x^{3} - \alpha \sqrt{t}\left(1-\frac{\pi^{2}}{4}\frac{x^{2}}{t}\right)^{\frac{1}{2}} + O\left(\frac{1}{\sqrt{t}}\right),
    \end{equation}
    where the error term is uniform for $\frac{\pi}{2}\frac{x}{\sqrt{t}}$ on any compact subinterval of $(0,1)$.

    \item[\rm (3)] (Transition asymptotics of $u_{\sigma}(x,t)$ between $\mathcal{R}_{I}$ and $\mathcal{R}_{II}$) Let $\frac{\pi}{2}\frac{x}{\sqrt{t}}=1-\frac{1}{2}\left(\frac{\pi}{t}\right)^{\frac{2}{3}}s$.
    Then as $t\to +\infty$ and $x\to +\infty$, we have
    \begin{equation}\label{tranu}
      u_{\sigma}(x,t) = -\frac{1}{2}xt + \frac{2}{3\pi}t^{\frac{3}{2}} + \pi^{\frac{1}{3}}t^{\frac{1}{6}}\left(\sigma_{II}(s)-\frac{s^{2}}{4}\right) + O(t^{-\frac{1}{6}})
    \end{equation}
    uniformly for $s$ bounded. Here $\sigma_{II}(s)$ solves the $\sigma$-form of the second Painlev\'e equation \eqref{P2sigmaeq}
    with the boundary conditions \eqref{P2boundary1} and \eqref{P2boundary2}.

    \item[\rm (4)] (Asymptotics of $u_{\sigma}(x,t)$ in $\mathcal{R}_{III}$) As $t\to +\infty$ and $x\to 0^{+}$ such that $x^{2}t$ is bounded, we have
    \begin{equation}\label{smallxu}
      u_{\sigma}(x,t) = -\frac{1}{2}xt - \frac{4\alpha^{2}-1}{8x} + \frac{2}{x}\sigma_{III}(x^{2}t) + O(t^{-\frac{3}{2}}),
    \end{equation}
    where $\sigma_{III}(s)$ solves the $\sigma$-form of the third Painlev\'e equation \eqref{P3sigmaeq}
    with the boundary conditions \eqref{P3boundary1} and \eqref{P3boundary2}.
  \end{itemize}
\end{thm}

\begin{rem} The asymptotics \eqref{largexu} and \eqref{largetu} exhibit a phase transition near the critical curve $\frac{\pi}{2}\frac{x}{\sqrt{t}}=1$, analogous to that of the finite-temperature sine kernel determinant \cite[Remark 2]{X}. In the case of the finite-temperature sine kernel determinant, the transition asymptotics was shown  by the second author in \cite{X} to be described by the Hastings-McLeod solution of the  homogeneous Painlev\'e II equation with  parameter $\alpha=0$. For the finite-temperature Bessel kernel determinant studied in the present paper,  the transition asymptotics \eqref{tranu} involve  Jimbo-Miwa-Okamoto $\sigma$-form of the second Painlev\'e equation, which is corresponding to the Hamiltonian of the Hastings-McLeod solutions of the general Painlev\'e II equation with parameter $\alpha$. Similar transition has also been observed  in the studies of multi-critical unitary random matrix ensembles in the closing of a gap near the origin with an additional algebraic singularity at the origin \cite{CKV}.
\end{rem}

\begin{rem}
  Substituting the asymptotic expansion \eqref{tranu} into the PDE \eqref{PDE} and balancing the   leading-order term yields
  \begin{equation}\label{eq:sigma_3order}
    -\alpha^2+\sigma_{II} ''(s)^2-8 \sigma_{II} '(s)^3+4 s \sigma_{II} '(s)^2-2 \sigma_{II} ^{'''}(s) \sigma_{II} '(s) = 0.
  \end{equation}
  This equation is consistent with the $\sigma$-form of the second Painlev\'e equation \eqref{P2sigmaeq}.  Indeed, differentiating \eqref{P2sigmaeq} gives
  \begin{equation}\label{eq:dP2sigmaeq_2}
    2 \sigma_{II}'''+ 12(\sigma_{II}')^{2} -8s\sigma_{II}' + 4\sigma_{II}  = 0.
  \end{equation}
  Multiplying the equation \eqref{eq:dP2sigmaeq_2} by $-\sigma_{II}' $ and adding it to the $\sigma$-form of the second Painlev\'e equation \eqref{P2sigmaeq} reproduces exactly  the equation \eqref{eq:sigma_3order}.
\end{rem}

\begin{rem}
  Similar to finite-temperature sine kernel determinant \cite{X}, we expect that the asymptotics in \eqref{largexu}, \eqref{largetu} and \eqref{tranu} can be extended so that each of the two outer regimes $\mathcal{R}_{I}$ and $\mathcal{R}_{II}$ overlaps the transition regime, but more refined estimates of the error terms are required.
  These extensions are useful for deriving the asymptotics of $F_{\sigma}(x,t)$ in the regime where both $x$ and $t$ are large.
  We will study the asymptotics of $F_{\sigma}(x,t)$ in these regimes rigorously in a separate paper.
\end{rem}

\begin{rem}
  The transition asymptotics in the regime between $\mathcal{R}_{II}$ and $\mathcal{R}_{III}$ is not considered here. For the Airy kernel determinant, this region displays intriguing asymptotics \cite{CCR,CCR2} and analogous behavior is expected in our case. Besides, it would be interesting to extend the asymptotic results to a broader class of $\sigma$-functions, especially for those studied in \cite{R}. These problems will be left for future work.
\end{rem}

The rest of the paper is organized as follows. In Section \ref{RHforDet},  we introduce the Riemann-Hilbert (RH for short) problem for the  determinant \eqref{defFsigma} by using general theory of integral operators \cite{IIKS}. In Sections \ref{sec:large x}-\ref{sec:LargetBe} we carry out the Deift-Zhou nonlinear steepest descent analysis of   this RH problem in several different regimes \cite{DKMVZ1, DKMVZ2, DZ}. Finally, in Section \ref{sec:pfthm}, we use the results derived in Sections \ref{sec:large x}-\ref{sec:LargetBe} to prove the main theorems.

\section{Riemann-Hilbert problem for the finite-temperature Bessel kernel determinant }\label{RHforDet}
In \cite{R}, the author gave the RH characterization of the Fredholm determinant $F_{\sigma}(x,t)$ for a broad class of functions,  including the Fermi distribution $\sigma(z)$ in \eqref{defsigma}. We give a sketch here with a slight difference at the Bessel dressing step. Let $\mathcal{M}^{\sigma}_{x,t}$ be the multiplication operator on $(0,+\infty)$, which is defined by
\begin{equation}
  (\mathcal{M}^{\sigma}_{x,t}\psi)(z) = \sqrt{\sigma(z/x^{2},t)}\psi(z),\quad \psi\in L^{2}(0,+\infty).
\end{equation}
Then, $F_{\sigma}(x,t)$ admits the following expression \cite[(2.7)]{R}
\begin{equation}\label{Fsigmaeq}
  F_{\sigma}(x,t) = \det (I-\mathcal{K}_{x,t}^{\sigma}),\quad \mathcal{K}_{x,t}^{\sigma} = \mathcal{M}^{\sigma}_{x,t}\mathcal{K}_{\Be}\mathcal{M}^{\sigma}_{x,t},
\end{equation}
where  $\mathcal{K}_{\Be}$ is the integral operator acting on $L^{2}(0,+\infty)$ with the Bessel kernel \eqref{KBe}.
Define
\begin{equation}
  \mathbf{f}(z) = \sqrt{\frac{\sigma(z/x^{2},t)}{2}}C\left(
    \begin{array}{cc}
      J_{\alpha}(\sqrt{z})\\
      \sqrt{z}J_{\alpha}'(\sqrt{z})
    \end{array}
  \right),\quad
  \mathbf{g}(z) = \sqrt{\frac{\sigma(z/x^{2},t)}{2}}C^{-\top}\left(
    \begin{array}{cc}
      \sqrt{z}J_{\alpha}'(\sqrt{z})\\
      -J_{\alpha}(\sqrt{z})
    \end{array}
  \right)
\end{equation}
with
\begin{equation}
  C = \left(
    \begin{array}{cc}
      1  & 0 \\
      \frac{4\alpha^{2}+3}{8}  &  1
    \end{array}
  \right).
\end{equation}
Then $\mathcal{K}_{x,t}^{\sigma}$ is an integral operator acting on $L^{2}(0,+\infty)$ with the kernel
\begin{equation}\label{Kxtsigma}
  K_{x,t}^{\sigma}(\lambda,\mu)=\frac{\mathbf{f}(\lambda)^{\top}\mathbf{g}(\mu)}{\lambda-\mu}.
\end{equation}
By the theory of integrable kernel operators developed by Its, Izergin, Korepin and Slavnov \cite{IIKS}, the $2\times 2$ matrix function
\begin{equation}
  Y(z,x,t) = I - \int_{0}^{+\infty}\frac{\left((I-\mathcal{K}_{x,t}^{\sigma})^{-1}\mathbf{f}\right)(\lambda)\mathbf{g}(\lambda)^{\top}}{\lambda-z}\,d\lambda
\end{equation}
satisfies the following RH problem.
\begin{rhp}
  The function $Y(z) = Y(z,x,t)$ satisfies the following properties.
  \begin{itemize}
    \item[\rm (1)] $Y(z)$ is analytic in $\mathbb{C}\setminus[0,+\infty)$.

    \item[\rm (2)]  $Y(z)$ has continuous boundary values $Y_{+}(z)$ and $Y_{-}(z)$ as $z$ approaches the positive real axis from above and below, respectively.
    Moreover, they satisfy the jump condition
    \begin{equation}
      Y_{+}(z) = Y_{-}(z)J_{Y}(z),\quad
      J_{Y}(z) = I-2\pi i\mathbf{f}(z)\mathbf{g}(z)^{\top},\quad z>0.
    \end{equation}

    \item[\rm (3)] As $z\to\infty$, we have
    \begin{equation}
      Y(z) = I + O\left(\frac{1}{z}\right).
    \end{equation}

    \item[\rm (4)] As $z\to 0$, we have
    \begin{equation}
      Y(z) = \left\{
        \begin{array}{ll}
          O(\ln |z|), \quad if\,\, \alpha \geqslant 0,  \\
          \left(
            \begin{array}{cc}
              O(\ln |z|)  &  O(|z|^{\alpha})  \\
              O(\ln |z|)  &  O(|z|^{\alpha})
            \end{array}
          \right)
          \left(
            \begin{array}{cc}
              1 & 0 \\
              -\frac{4\alpha^{2}+3}{8}-\alpha & 1
            \end{array}
          \right),
          \quad if \,\, -1<\alpha<0.
        \end{array}
      \right.
    \end{equation}

  \end{itemize}
\end{rhp}

Next, we introduce the Bessel dressing transformation
\begin{equation}\label{defPsi}
  \Psi(z) = Y(z)\Phi^{(\Be)}(z),
\end{equation}
where $\Phi^{(\Be)}(z)$ is defined in \eqref{Besselmodel}. Then $\Psi(z)$ satisfies the following RH problem.
\begin{rhp} \label{RHPPsi}
  The function  $\Psi(z)$  satisfies the following properties.
  \begin{itemize}
    \item[\rm (1)] $\Psi(z)$ is analytic in $\mathbb{C}\setminus [0,+\infty)$.

    \item[\rm (2)]$\Psi(z)$  satisfies the jump condition
      \begin{equation}\label{Psijump}
        \Psi_{+}(z) = \Psi_{-}(z)
        \left(
          \begin{array}{cc}
            e^{-i\pi \alpha} &1- \sigma(z/x^{2},t)\\
            0  & e^{i\pi \alpha}
          \end{array}
        \right),  \quad  z>0.
      \end{equation}

    \item[\rm (3)]  As $z\to\infty$, we have
      \begin{equation}\label{Psiinfty}
        \Psi(z) = \left(I + \frac{\Psi_{1}}{z} + O\left(\frac{1}{z^{2}}\right)\right)z^{-\frac{1}{4}\sigma_{3}}Ge^{-i\sqrt{z}\sigma_{3}}
        \times \left\{
        \begin{array}{ll}
          \left(
            \begin{array}{cc}
              1 & 0\\
              e^{-i\pi\alpha} & 1
            \end{array}
          \right), & 0<\arg z<\frac{\pi}{2}, \\

          I, & \frac{\pi}{2} <\arg z<\frac{3}{2}\pi, \\

          \left(
            \begin{array}{cc}
              1 & 0\\
              -e^{i\pi\alpha} & 1
            \end{array}
          \right), & \frac{3}{2}\pi<\arg z<2\pi,
        \end{array}
        \right.
      \end{equation}
      where the branches are chosen such that $\arg z\in(0,2\pi)$, $\sigma_{3} = \operatorname{diag}(1,-1)$ is the third Pauli matrix, and
      \begin{equation}\label{defG}
        G = \frac{1}{\sqrt{2}}\left(
          \begin{array}{cc}
            1 & -i  \\
            -i & 1
          \end{array}
        \right).
      \end{equation}

    \item[\rm (4)]  As $z\to 0$, we have
      \begin{equation}\label{Psi0}
        \Psi(z) =
        \left\{
          \begin{array}{l}
            O(|z|^{\frac{1}{2}\alpha}\ln |z|),  \quad  -1<\alpha<0, \\

            \left(
              \begin{array}{cc}
                O(\ln |z|)&O(\ln^{2} |z|)\\
                O(\ln |z|)&O(\ln^{2} |z|)
              \end{array}
            \right),  \quad   \alpha=0, \\

            \left(
              \begin{array}{cc}
                O(|z|^{\frac{1}{2}\alpha}\ln |z|)&O(|z|^{-\frac{1}{2}\alpha}\ln |z|)\\
                O(|z|^{\frac{1}{2}\alpha}\ln |z|)&O(|z|^{-\frac{1}{2}\alpha}\ln |z|)
              \end{array}\right),   \quad   \alpha>0.
          \end{array}
        \right.
      \end{equation}
  \end{itemize}
\end{rhp}

\begin{rem}
  The asymptotic expansion \eqref{Psiinfty} follows from  \eqref{defPsi} and the asymptotics of $\Phi^{(Be)}(z)$ at infinity; see \eqref{Besselinfty}  and \cite[(3.35)]{R}. For $\arg z$ in any compact subset of $(0,2\pi)$,  the  asymptotics \eqref{Psiinfty}  is simplified to
  \begin{equation}
    \Psi(z) = \left(I + O\left(\frac{1}{z}\right)\right)z^{-\frac{1}{4}\sigma_{3}}Ge^{-i\sqrt{z}\sigma_{3}},  \end{equation}
 since $e^{2i\sqrt{z}} $ is exponentially small in this region.   For $z$ near the positive real axis, $\sigma(z/x^{2},t)\to 0$ as $z\to \infty$. Therefore the asymptotic behavior \eqref{Psiinfty} is consistent with the jump condition \eqref{Psijump} as can be seen by noting that
 \begin{equation}
    z_+^{-\frac{1}{4}\sigma_{3}}Ge^{-i\sqrt{z}_+\sigma_{3}}\left( \begin{array}{cc}
              1 & 0\\
              e^{-i\pi\alpha} & 1
            \end{array}
          \right)= z_-^{-\frac{1}{4}\sigma_{3}}Ge^{-i\sqrt{z}_-\sigma_{3}}\left(\begin{array}{cc}
              1 & 0\\
              -e^{i\pi\alpha} & 1
            \end{array} \right)\left(
          \begin{array}{cc}
            e^{-i\pi \alpha} &1\\
            0  & e^{i\pi \alpha}
          \end{array}
        \right), \end{equation}
where $z\in(0,+\infty)$ and the branches are chosen such that $\arg z\in(0,2\pi)$.
\end{rem}

\begin{pro}
  We have the differential identities
  \begin{equation}\label{partialxlnF}
    \partial_{x} \ln F_{\sigma}(x,t) = \frac{1}{x}(\Psi_{1})_{12} - \frac{4\alpha^{2}-1}{8x},
  \end{equation}
  \begin{equation}\label{partialtlnF}
    \partial _{t}\ln F_{\sigma}(x,t) = \frac{ie^{i\pi \alpha}}{2\pi}\int_{0}^{+\infty} (\Psi_{+}^{-1}(z)\partial _{z}\Psi_{+}(z))_{21} (1-\sigma(z/x^{2},t))\sigma(z/x^{2},t) \,dz,
  \end{equation}
  and
  \begin{equation}\label{uid}
    u_{\sigma}(x,t) = -\frac{1}{x}(\Psi_{1})_{12} - \frac{1}{2}xt,
  \end{equation}
  where $\Psi_{1}$ is defined in \eqref{Psiinfty}.
\end{pro}
\begin{proof}
The equations  \eqref{partialxlnF} and \eqref{uid} follow directly from \cite[(3.19)]{R}, \eqref{defPsi} and \eqref{defu}.  Therefore, it remains to prove  \eqref{partialtlnF}. Denote the integral kernel of the resolvent operator $\mathcal{K}_{x,t}^{\sigma}(I-\mathcal{K}_{x,t}^{\sigma})^{-1}$ by $R_{x,t}^{\sigma}(\lambda,\mu)$.
  Then from \eqref{Fsigmaeq} and \eqref{Kxtsigma}, we have
  \begin{equation}\label{partialtlnF1}
    \begin{aligned}
      \partial_{t} \ln F_{\sigma}(x,t) &= -\tr((I-\mathcal{K}_{x,t}^{\sigma})^{-1}\frac{\partial \mathcal{K}_{x,t}^{\sigma}}{\partial t})  \\
      &= -\int_{0}^{+\infty}R_{x,t}^{\sigma}(z,z)\,\partial _{t}\ln \sigma(z/x^{2},t) \,dz .
    \end{aligned}
  \end{equation}
  From \cite[(3.18), (3.38)]{R}, we have for $\lambda,\mu>0$,
  \begin{equation}
    \begin{aligned}
      R_{x,t}^{\sigma}(\lambda,\mu) &= \frac{\mathbf{f}(\lambda)^{\top}Y_{+}(\lambda)^{\top}Y_{+}(\mu)^{-\top}\mathbf{g}(\mu)}{\lambda-\mu}  \\
      &= \frac{\mathbf{f}(\lambda)^{\top}\Phi^{(\Be)}_{+}(\lambda)^{-\top}\Psi_{+}(\lambda)^{\top}\Psi_{+}(\mu)^{-\top}\Phi^{(\Be)}_{+}(\mu)^{\top}\mathbf{g}(\mu)}{\lambda-\mu}\\
      &= \frac{ie^{i\pi\alpha}}{2\pi} \sqrt{\sigma(\lambda/x^{2},t)\sigma(\mu/x^{2},t)} \frac{(\Psi_{+}^{-1}(\mu)\Psi_{+}(\lambda))_{21}}{\mu-\lambda}.
    \end{aligned}
  \end{equation}
  Letting $\mu\to\lambda$, we derive
  \begin{equation}\label{resolvent}
    \begin{aligned}
      R_{x,t}^{\sigma}(\lambda,\lambda) &= \frac{ie^{i\pi\alpha}}{2\pi}\sigma(\lambda/x^{2},t)(\partial_{\lambda}\Psi_{+}^{-1}(\lambda)\Psi_{+}(\lambda))_{21}  \\
      &= -\frac{ie^{i\pi\alpha}}{2\pi}\sigma(\lambda/x^{2},t)(\Psi_{+}^{-1}(\lambda)\partial_{\lambda}\Psi_{+}(\lambda))_{21}.
    \end{aligned}
  \end{equation}
  Substituting \eqref{resolvent} into \eqref{partialtlnF1} and using the fact that
  \begin{equation}
    \partial_{t}\sigma(z,t) = e^{z-t}\sigma^{2}(z,t) = (1-\sigma(z,t))\sigma(z,t),
  \end{equation}
  we obtain \eqref{partialtlnF}.
\end{proof}

\section{Large $x$ asymptotics of $\Psi(z)$}\label{sec:large x}

In this section, we perform the nonlinear steepest descent analysis \cite{DKMVZ1, DKMVZ2, DZ} of the RH problem for $\Psi(z)$ as  $x\to+\infty $ for $t\leqslant M$ with any constant $M>0$. In the final subsection, we will  extend the analysis to the regime $t\in[M',cx^{2}]$ with $0<c<\frac{\pi^{2}}{4}$ with a large enough constant $M'$.

\subsection{Scaling and normalization: $\Psi\to T$}
To normalize the behavior at infinity, we introduce the transformation
\begin{equation}\label{defM}
  T(z) = x^{\frac{1}{2}\sigma_{3}}\Psi(x^{2}z)e^{ix\sqrt{z}\sigma_{3}}.
\end{equation}
Unless otherwise specified, the branches of the multivalued functions in this paper are taken such that $\arg z\in(0,2\pi)$.

Then $T(z)$ satisfies the following RH problem.
\begin{rhp}
  The function $T(z)$ satisfies the following properties.
  \begin{itemize}
    \item[\rm (1)] $T(z)$ is analytic in $\mathbb{C}\setminus  [0,+\infty)$.

    \item[\rm (2)] $T(z)$ satisfies the jump condition
      \begin{equation}\label{Mjump}
        T_{+}(z) = T_{-}(z) e^{-ix\sqrt{z}_{-}\sigma_{3}}
        \left(
          \begin{array}{cc}
            e^{-i\pi \alpha} & 1-\sigma(z,t) \\
            0  &  e^{i\pi \alpha}
          \end{array}
        \right)e^{ix\sqrt{z}_{+}\sigma_{3}},\quad z>0.
      \end{equation}

    \item[\rm (3)] As $z\to \infty$, we have
      \begin{equation}
        T(z) = \left(I+O\left(\frac{1}{z}\right)\right)z^{-\frac{1}{4}\sigma_{3}}G\times \left\{
        \begin{array}{ll}
          \left(
            \begin{array}{cc}
              1 & 0\\
              e^{-i\pi\alpha}e^{2ix\sqrt{z}} & 1
            \end{array}
          \right), & 0<\arg z<\frac{\pi}{2}, \\

          I, & \frac{\pi}{2} <\arg z<\frac{3}{2}\pi, \\

          \left(
            \begin{array}{cc}
              1 & 0\\
              -e^{i\pi\alpha}e^{2ix\sqrt{z}} & 1
            \end{array}
          \right), & \frac{3}{2}\pi<\arg z<2\pi
        \end{array}
        \right.
      \end{equation}
      with $G$ defined in \eqref{defG}.

    \item[\rm (4)] As $z\to 0$, $T(z)$ has the same asymptotic behavior as $\Psi(z)$.

  \end{itemize}
\end{rhp}

\subsection{Transformation: $T\to S$}
The matrix in \eqref{Mjump} can be factorized in the following way
\begin{equation}
  \begin{aligned}\label{JumpFactor}
    \left(
      \begin{array}{cc}
        e^{-i\pi\alpha}  &  1-\sigma(z,t)\\
        0 & e^{i\pi\alpha}
      \end{array}
    \right)
    = &\left(
        \begin{array}{cc}
          1 & 0\\
          e^{i\pi\alpha}\frac{1}{1-\sigma(z,t)}  &  1
        \end{array}
      \right)\\
    &\times
    \left(
      \begin{array}{cc}
         0 &  1-\sigma(z,t)  \\
        -\frac{1}{1-\sigma(z,t)}  &  0
      \end{array}
    \right)
    \left(
      \begin{array}{cc}
        1  & 0 \\
        e^{-i\pi\alpha}\frac{1}{1-\sigma(z,t)}  &  1
      \end{array}
    \right).
  \end{aligned}
\end{equation}

\noindent From \eqref{defsigma} we have
\begin{equation}
  \frac{1}{1-\sigma(z,t)} = 1+e^{t-z}.
\end{equation}
Based on the above factorization, we define
\begin{equation}\label{defS}
  S(z) = T(z)
  \left\{
    \begin{array}{cc}
      \left(
        \begin{array}{cc}
          1 & 0 \\
          -e^{-i\pi\alpha}\frac{1}{1-\sigma(z,t)}e^{2ix\sqrt{z}} & 1
        \end{array}
      \right)
      , &  z\in \Omega_{1}, \\

      I, &  z\in \Omega_{2}, \\

      \left(
        \begin{array}{cc}
          1 & 0 \\
          e^{i\pi\alpha}\frac{1}{1-\sigma(z,t)}e^{2ix\sqrt{z}} & 1
        \end{array}
      \right)
      , &  z\in \Omega_{3}.
    \end{array}
  \right.
\end{equation}

\begin{figure}[h]
  \centering
  \includegraphics[width=0.4\textwidth]{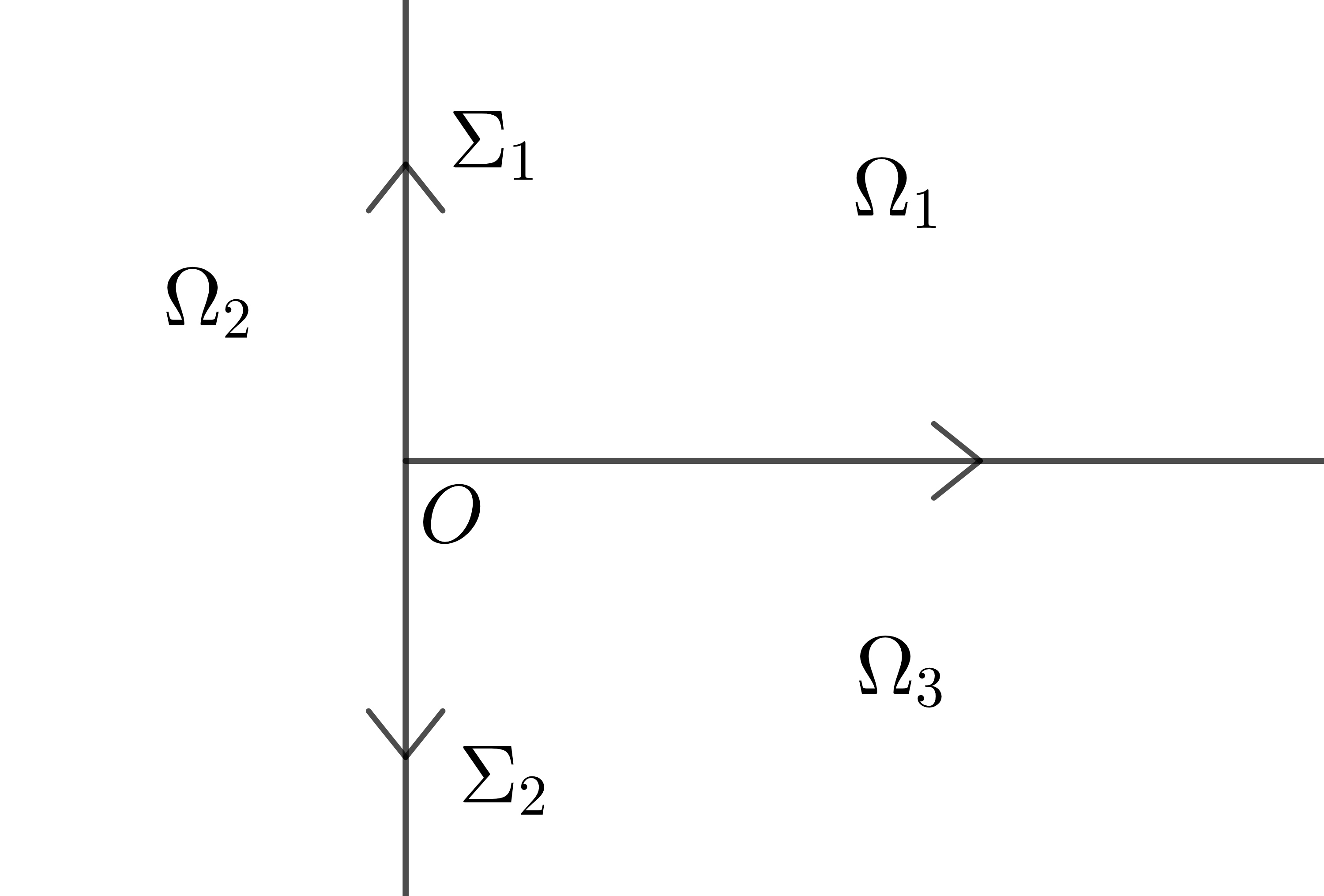}
  \caption{Jump contours and regions for the RH problem for $S(z)$ \label{Scontours}}
\end{figure}

\begin{rhp} \label{RHPS}
  The function $S(z)$ satisfies the following properties.
  \begin{itemize}
    \item[\rm (1)]  $S(z)$ is analytic in $\mathbb{C}\setminus \left(i\mathbb{R} \cup [0,+\infty) \right)$; see Figure \ref{Scontours}.

    \item[\rm (2)]  $S(z)$ satisfies the jump condition
      \begin{equation} \label{Sjump}
        S_{+}(z) = S_{-}(z)J_{S}(z), \quad
        J_{S}(z) =
        \left\{
          \begin{array}{cc}
            \left(
              \begin{array}{cc}
                1 & 0 \\
                e^{-i\pi\alpha}\frac{1}{1-\sigma(z,t)}e^{2ix\sqrt{z}} & 1
              \end{array}
            \right),  &  z\in \Sigma_{1}, \\

            \left(
              \begin{array}{cc}
                1 & 0\\
                e^{i\pi\alpha}\frac{1}{1-\sigma(z,t)}e^{2ix\sqrt{z}} & 1
              \end{array}
            \right),  &  z\in \Sigma_{2}, \\

            \left(
              \begin{array}{cc}
                0  &  1-\sigma(z,t)\\
                -\frac{1}{1-\sigma(z,t)}  &  0
              \end{array}
            \right),  &  z\in (0,+\infty).
          \end{array}
        \right.
      \end{equation}

    \item[\rm (3)]  As $z\to \infty$, we have
      \begin{equation}
        S(z) = \left(I+O\left(\frac{1}{z}\right)\right)z^{-\frac{1}{4}\sigma_{3}}G.
      \end{equation}

    \item[\rm (4)]  As $z\to 0$, we have
    \begin{equation}\label{S0}
      S(z) =
      \left\{
        \begin{array}{l}
          O(|z|^{\frac{1}{2}\alpha}\ln |z|)C_{1}(z),  \quad  -1<\alpha<0, \\

          \left(
            \begin{array}{cc}
              O(\ln |z|)&O(\ln^{2} |z|)\\
              O(\ln |z|)&O(\ln^{2} |z|)
            \end{array}
          \right)C_{1}(z),  \quad   \alpha=0, \\

          \left(
            \begin{array}{cc}
              O(|z|^{\frac{1}{2}\alpha}\ln |z|)&O(|z|^{-\frac{1}{2}\alpha}\ln |z|)\\
              O(|z|^{\frac{1}{2}\alpha}\ln |z|)&O(|z|^{-\frac{1}{2}\alpha}\ln |z|)
            \end{array}\right)C_{1}(z),   \quad   \alpha>0,
         \end{array}
      \right.
    \end{equation}
    with
    \begin{equation}
      C_{1}(z) =
      \left\{
        \begin{array}{cc}
          \left(
            \begin{array}{cc}
              1 & 0 \\
              -e^{-i\pi\alpha}\frac{1}{1-\sigma(0,t)} & 1
            \end{array}
          \right), &  z\in \Omega_{1}, \\

          I, &  z\in \Omega_{2}, \\

          \left(
            \begin{array}{cc}
              1 & 0\\
              e^{i\pi\alpha}\frac{1}{1-\sigma(0,t)} & 1
            \end{array}
          \right), &  z\in \Omega_{3}.
        \end{array}
      \right.
    \end{equation}

  \end{itemize}
\end{rhp}

\subsection{Global parametrix}
We seek a global parametrix $N(z)$ that satisfies  the following RH problem.

\begin{rhp}
  The function $N(z)$ satisfies the following properties.
  \begin{itemize}
    \item[\rm (1)] $N(z)$ is analytic in $\mathbb{C}\setminus  [0,+\infty)$.

    \item[\rm (2)] $N(z)$ satisfies the jump condition
      \begin{equation}\label{Njump}
        N_{+}(z) = N_{-}(z)\left(
        \begin{array}{cc}
          0  &  1-\sigma(z,t)\\
          -\frac{1}{1-\sigma(z,t)}  &  0
        \end{array}
        \right), \quad z>0.
      \end{equation}

    \item[\rm (3)] As $z\to \infty$, we have
      \begin{equation}
        N(z) = \left(I + \frac{N_{1}}{z} + O\left(\frac{1}{z^{2}}\right)\right)z^{-\frac{1}{4}\sigma_{3}}G.
      \end{equation}

  \end{itemize}
\end{rhp}

A solution to the above RH problem is given by
\begin{equation}\label{defN}
  N(z) = \left(
    \begin{array}{cc}
      1  & 0 \\
      i d_{1}(t)   &  1
    \end{array}
  \right)z^{-\frac{1}{4}\sigma_{3}}Ge^{d(z)\sigma_{3}}
\end{equation}
with
\begin{equation} \label{defd}
  d(z) = -\frac{\sqrt{z}}{2\pi i}\int_{0}^{+\infty}\frac{\ln(1-\sigma(\zeta,t))}{\sqrt{\zeta}}\frac{d\zeta}{\zeta -z}
\end{equation}
and
\begin{equation}\label{d1eq}
  d_{1}(t) = \frac{1}{2\pi i}\int_{0}^{+\infty}\frac{\ln(1-\sigma(\zeta,t))}{\sqrt{\zeta}}\,d\zeta.
\end{equation}
Here $d(z)$ is analytic in $\mathbb{C}\setminus[0,+\infty)$ and satisfies
\begin{equation}\label{djump}
  d_{+}(z) + d_{-}(z) = -\ln(1-\sigma(z,t)), \quad z>0
\end{equation}
and
\begin{equation}
  d(z) = \frac{d_{1}(t)}{\sqrt{z}} + O\left(\frac{1}{z}\right), \quad z\to\infty.
\end{equation}
From \eqref{defN}, we have
\begin{equation}\label{N112}
  (N_{1})_{12} = id_{1}(t).
\end{equation}
For later use, we define
\begin{equation}\label{defF}
  F(z) = d(z) + \frac{1}{2}\ln(1-\sigma(z,t)).
\end{equation}
Then we have the following property.
\begin{pro}\label{proF}
  For $t\leqslant M$ with any constant $M>0$,  we have
  \begin{equation}\label{F0}
    F(z) = c_{1}(t)\sqrt{z}(1 + O(z)),\quad z\to 0,
  \end{equation}
  where
  \begin{equation}\label{defc1t}
    c_{1}(t) = \frac{2i}{\pi}\int_{0}^{+\infty}\frac{d\zeta}{1+e^{\zeta^{2}-t}},
  \end{equation}
 and  the error term is uniform for $t\leqslant M$.
\end{pro}
\begin{proof}
  We first compute the derivative of $d(z)$. Using \eqref{defd} and integration by parts, we have
  \begin{equation}\label{d'}
    \begin{aligned}
      d'(z) = &\frac{1}{2\pi i}\int_{0}^{+\infty}\ln(1+e^{t-\zeta})\frac{\zeta+z}{2\sqrt{\zeta}\sqrt{z}(\zeta-z)^{2}}\,d\zeta  \\
      = &\frac{1}{2\pi i}\int_{0}^{+\infty}\frac{1}{1+e^{\zeta-t}}\frac{\sqrt{\zeta}}{\sqrt{z}(z-\zeta)}\,d\zeta  \\
      = &\frac{1}{2\pi i}\int_{0}^{+\infty}\frac{1}{1+e^{\zeta^{2}-t}}\frac{2\zeta^{2}}{\sqrt{z}(z-\zeta^{2})}\,d\zeta  \\
      = &-\frac{1}{\pi i\sqrt{z}}\int_{0}^{+\infty}\frac{d\zeta}{1+e^{\zeta^{2}-t}} - \frac{\sqrt{z}}{\pi i}\int_{0}^{+\infty}\frac{1}{1+e^{\zeta^{2}-t}}\frac{d\zeta}{\zeta^{2}-z}  \\
      = &\frac{1}{2 \sqrt{z}}c_{1}(t) + \frac{i}{2\pi}\int_{\mathbb{R}}\frac{1}{1+e^{\zeta^{2}-t}}\frac{1}{\zeta-\sqrt{z}}\,d\zeta,
    \end{aligned}
  \end{equation}
  where $c_1(t)$ is given in \eqref{defc1t}.
  Replacing the integration path by $\Gamma = (-\infty,-1]\cup\{e^{i\theta}|\theta\in(-\pi,0)\}\cup[1,+\infty)$, and then expanding $\left(\zeta-\sqrt{z}\right)^{-1}$ as $z\to 0$, we obtain
  \begin{equation}
    d'(z) = \frac{1}{2 \sqrt{z}}c_{1}(t) + \frac{i}{2\pi}\sum_{n=0}^{+\infty} \int_{\Gamma}\frac{1}{1+e^{\zeta^{2}-t}}\frac{d\zeta }{\zeta^{n+1}}z^{\frac{n}{2}}.
  \end{equation}
  From \eqref{djump} and \eqref{defF} we see that $\sqrt{z}F(z)$ is analytic near $z=0$. Therefore, the expansion of $F(z)$ contains only odd powers of $\sqrt{z}$. Since $\ln(1-\sigma(z,t))$ is analytic at $z=0$, we have
  \begin{equation}\label{F'}
    F'(z) = \frac{1}{2 \sqrt{z}}c_{1}(t) + \sum_{n=0}^{+\infty}a_{n}z^{n+\frac{1}{2}},
  \end{equation}
  with
  \begin{equation}
    a_{n} = \frac{i}{2\pi}\int_{\Gamma}\frac{1}{1+e^{\zeta^{2}-t}}\frac{d\zeta}{\zeta^{2n+2}}.
  \end{equation}
  The coefficients satisfy
  \begin{equation}
    |a_{n}|\leqslant \frac{e^{t}}{\pi}\int_{1}^{+\infty}e^{-\zeta^{2}}\,d\zeta + M_{1}e^{t} \leqslant M_{2}e^{t},\quad n\geqslant 0
  \end{equation}
  for some $M_{1},M_{2}>0$. Integrating both sides of \eqref{F'}, we obtain \eqref{F0}.
\end{proof}

\subsection{Local parametrix}
Let $U(z_{0},r)$ denote the open disk $\{z\in\mathbb{C}\mid|z-z_{0}|<r\}$.
We look for a parametrix $P^{(0)}(z)$ defined in $U(0,\delta)$ with some constant $0<\delta<1$, which satisfies the following RH problem.
\begin{rhp}\label{largexlocalrhp}
  The function $P^{(0)}(z)$ satisfies the following properties.
  \begin{itemize}
    \item[\rm (1)]$P^{(0)}(z)$ is analytic in $U(0,\delta)\setminus \left(i\mathbb{R} \cup [0,+\infty) \right)$.
    \item[\rm (2)]$P^{(0)}(z)$ satisfies the same jump condition as $S(z)$ on $U(0,\delta)\cap  \left(i\mathbb{R} \cup [0,+\infty) \right)$.

    \item[\rm (3)]As $x\to +\infty$, we have
    \begin{equation}\label{PNinv}
      P^{(0)}(z)N^{-1}(z) = I + O\left(\frac{1}{x}\right),\quad z\in\partial U(0,\delta).
    \end{equation}
  \end{itemize}
\end{rhp}

A solution to the above RH problem can be constructed as follows:
\begin{equation}\label{defP0}
  P^{(0)}(z) = E(z)\Phi^{(\Be)}(x^{2}z)C^{(0)}(z)e^{ix\sqrt{z}\sigma_{3}}(1-\sigma(z,t))^{-\frac{1}{2}\sigma_{3}},
\end{equation}
with $\Phi^{(\Be)}(z)$ defined in \eqref{Besselmodel} and
\begin{equation}\label{deflargexE}
  E(z) = N(z)(1-\sigma(z,t))^{\frac{1}{2}\sigma_{3}}G^{-1}z^{\frac{1}{4}\sigma_{3}}x^{\frac{1}{2}\sigma_{3}},\quad C^{(0)}(z) = \left\{
    \begin{array}{ll}
      \left(
        \begin{array}{cc}
          1 & 0\\
          -e^{-i\pi\alpha} & 1
        \end{array}
      \right), & 0<\arg z<\frac{\pi}{2}, \\

      I, & \frac{\pi}{2} <\arg z<\frac{3}{2}\pi, \\

      \left(
        \begin{array}{cc}
          1 & 0\\
          e^{i\pi\alpha} & 1
        \end{array}
      \right), & \frac{3}{2}\pi<\arg z<2\pi.
    \end{array}
  \right.
\end{equation}
Below, we verify that $P^{(0)}(z)$ indeed satisfies RH problem \ref{largexlocalrhp}.
From \eqref{Njump}, it is seen that $E(z)$ is analytic in $U(0,\delta)\setminus \{0\}$.
As $z\to 0$, we have from \eqref{defN}, \eqref{defF} and \eqref{F0} that
\begin{equation}
  \begin{aligned}
    E(z) &= \left(
    \begin{array}{cc}
      1  & 0 \\
      i d_{1}(t)   &  1
    \end{array}
    \right)z^{-\frac{1}{4}\sigma_{3}}Ge^{F(z)\sigma_{3}}G^{-1}z^{\frac{1}{4}\sigma_{3}}x^{\frac{1}{2}\sigma_{3}}\\
    &= \left(
    \begin{array}{cc}
      1  & 0 \\
      i d_{1}(t)   &  1
    \end{array}
    \right)\left(
      \begin{array}{cc}
        e^{F(z)}+e^{-F(z)} & i(e^{F(z)}-e^{-F(z)})/\sqrt{z}\\
        -i(e^{F(z)}-e^{-F(z)})\sqrt{z} & e^{F(z)}+e^{-F(z)}
      \end{array}
    \right)x^{\frac{1}{2}\sigma_{3}} = O(1).
  \end{aligned}
\end{equation}
Therefore, $E(z)$ is analytic in $U(0,\delta)$.
This, together with \eqref{Besseljump}, implies that $P^{(0)}(z)$ satisfies the same jump condition as $S(z)$ on $U(0,\delta)\cap  \left(i\mathbb{R} \cup [0,+\infty) \right)$ as given in \eqref{Sjump}.
Since $N(z)$ and $\sigma(z,t)$ are independent of $x$, the condition \eqref{PNinv} follows immediately from \eqref{defP0} and \eqref{Besselinfty}.

\subsection{Small-norm RH problem}
Define
\begin{equation}\label{defR1}
  R(z)=
  \left\{
    \begin{array}{cc}
      S(z)N^{-1}(z),  &  |z|>\delta,\\
      S(z)P^{(0)}(z)^{-1},  &  |z|<\delta.
    \end{array}
  \right.
\end{equation}
Then $R(z)$ satisfies the following RH problem.
\begin{rhp} \label{RHPR1}
  The function $R(z)$ satisfies the following properties.
  \begin{itemize}
    \item[\rm (1)]  $R(z)$ is analytic in $\mathbb{C}\setminus \Sigma_{R}$ with $\Sigma_{R} = \partial U(0,\delta) \cup (i\mathbb{R}\setminus U(0,\delta))$.

    \item[\rm (2)]  $R(z)$ satisfies the jump condition
      \begin{equation} \label{R1jump}
        R_{+}(z) = R_{-}(z)J_{R}(z), \quad
        J_{R}(z) =
        \left\{
          \begin{array}{cc}
            P^{(0)}(z)N^{-1}(z),  &  z\in \partial U(0,\delta),  \\
            N(z)J_{S}(z)N^{-1}(z),  &  z\in \Sigma_{R}\setminus \partial U(0,\delta).
          \end{array}
        \right.
      \end{equation}

    \item[\rm (3)]  As $z\to \infty$, we have
      \begin{equation}
        R(z) = I+\frac{R_{1}}{z}+O\left(\frac{1}{z^{2}}\right).
      \end{equation}
  \end{itemize}
\end{rhp}
\noindent From \eqref{R1jump},\eqref{Sjump} and \eqref{defN}, we have for $z\in \Sigma_{R}\setminus \partial U(0,\delta)$,
\begin{equation}
  J_{R}(z) = \left(
    \begin{array}{cc}
      1  &  0\\
      id_{1}(t)   &  1
    \end{array}
  \right)z^{-\frac{1}{4}\sigma_{3}}G
  \left(
    \begin{array}{cc}
      1 & 0 \\
      e^{\pm i\pi\alpha}(1+e^{t-z})e^{2ix\sqrt{z}-2d(z)} & 1
    \end{array}
  \right)G^{-1}z^{\frac{1}{4}\sigma_{3}}
  \left(
    \begin{array}{cc}
      1  & 0 \\
      -id_{1}(t)   &  1
    \end{array}
  \right).
\end{equation}
Since
\begin{equation}
  \Re(-2d(z)) = \frac{1}{\pi}\int_{0}^{+\infty}\frac{\ln(1-\sigma(z,t))}{\sqrt{\zeta}}\Im\left(\frac{\sqrt{z}}{\zeta-z}\right)\,d\zeta<0,\quad z\in i\mathbb{R}\setminus\{0\},
\end{equation}
we have for $t\leqslant M$,
\begin{equation}
  J_{R}(z) = I + O(e^{-\sqrt{2}|z|^{\frac{1}{2}}x}), \quad z\in i\mathbb{R}\setminus \partial U(0,\delta).
\end{equation}
Combining this with \eqref{PNinv}, we get
\begin{equation}
  J_{R}(z) = I + O\left(\frac{1}{x}\right),\quad z\in \Sigma_{R}.
\end{equation}
Then, by standard arguments (see \cite{D, DZ}), we obtain
\begin{equation}\label{R1decay}
  R(z) = I + O\left(\frac{1}{x(1+|z|)}\right)
\end{equation}
and
\begin{equation}\label{dR1decay}
  \frac{d}{dz}R(z) = I + O\left(\frac{1}{x(1+|z|^{2})}\right),
\end{equation}
where the error terms are uniform for $z\in\mathbb{C}\setminus\Sigma_{R}$ and $t\leqslant M$. Moreover, from \eqref{R1jump}, \eqref{defN}, \eqref{defP0}, \eqref{R1decay} and \eqref{Besselinfty}, we have as $x\to+\infty$
\begin{equation}\label{largexR112}
  \begin{aligned}
    (R_{1})_{12} &= \frac{1}{2\pi i}\int_{\partial U(0,\delta)}(J_{R})_{12}(w)\,dw + O\left(\frac{1}{x^{2}}\right) = \frac{4\alpha^{2}-1}{8x} + O\left(\frac{1}{x^{2}}\right),
  \end{aligned}
\end{equation}
where the error terms are uniform for $t\leqslant M$ with any given constant $M>0$.

\subsection{Asymptotic analysis for $t\in[M',cx^{2}]$ with $0<c<\frac{\pi^{2}}{4}$}\label{sec:largexlt}
In this section, we perform the RH analysis for $\Psi(z)$ as $x\to +\infty$ for $t\in[M',cx^{2}]$ with a large enough constant $M'$ and $0<c<\frac{\pi^{2}}{4}$. The first few transformations $\Psi\to T \to S$ and the global parametrix are the same as in \eqref{defM}, \eqref{defS} and \eqref{defN}. We replace the conformal mapping in the local parametrix $\eqref{defP0}$ by $f_{0}(z)=-(-ix\sqrt{z}+F(z))^{2}$ with $F(z)$ defined in \eqref{defF}.
For $t\geqslant M'$, the coefficients in the expansion of $F'(z)$ in \eqref{F'} satisfy
\begin{equation}\label{c1tas}
  c_{1}(t) = \frac{2i}{\pi}\int_{0}^{+\infty}\frac{\sqrt{t}\,d\zeta}{1+e^{t(\zeta^{2}-1)}} = \frac{2i}{\pi}\sqrt{t}\left(1+O\left(\frac{1}{t^{2}}\right)\right),
\end{equation}
and
\begin{equation}
  a_{n} = \frac{i}{2\pi}\int_{\Gamma}\frac{1}{1+e^{t(\zeta^{2}-1)}}\frac{1}{t^{n+\frac{1}{2}}\zeta^{2n+2}}\,d\zeta = O\left(\frac{1}{t^{n+\frac{1}{2}}}\right).
\end{equation}
Therefore, we have
\begin{equation}
  F(z)=c_{1}(t)\sqrt{z}(1+O(t^{-1}z)), \quad z\to 0,
\end{equation}
where the error term is uniform for $t\geqslant M'$.
Then, $f_{0}(z)$ satisfies
\begin{equation}
  f_{0}(z) = \left(x+ic_{1}(t)\right)^{2}z(1+O(t^{-1}z)), \quad z\to 0.
\end{equation}
We replacing the local parametrix \eqref{defP0} by
\begin{equation}\label{defP0hat}
  \hat{P}^{(0)}(z) = \hat{E}(z)\Phi^{(\Be)}(f_{0}(z))C^{(0)}(z)e^{ix\sqrt{z}\sigma_{3}}(1-\sigma(z,t))^{-\frac{1}{2}\sigma_{3}},
\end{equation}
where
\begin{equation}
  \hat{E}(z) = D(t)z^{-\frac{1}{4}\sigma_{3}}f_{0}(z)^{\frac{1}{4}\sigma_{3}},\quad D(t) = \left(
    \begin{array}{cc}
      1  &  0  \\
      id_{1}(t) &  1
    \end{array}
  \right).
\end{equation}
Then from \eqref{defN}, \eqref{c1tas} and \eqref{Besselinfty} we have
\begin{equation}\label{JRhat}
  D^{-1}(t)\hat{P}^{(0)}(z)N^{-1}(z)D(t) = I + O\left(\frac{1}{x}\right),
  \quad z\in\partial U(0,\delta).
\end{equation}
Define
\begin{equation}\label{defRhat}
  \hat{R}(z) =
  \left\{
    \begin{array}{cc}
      D^{-1}(t)S(z)N^{-1}(z)D(t),  &  |z|>\delta,\\
      D^{-1}(t)S(z)(\hat{P}^{(0)}(z))^{-1}D(t),  &  |z|<\delta.
    \end{array}
  \right.
\end{equation}
Then, $\hat{R}(z)$ satisfies the following RH problem.
\begin{rhp} \label{RHPRhat}
  The function $\hat{R}(z)$ satisfies the following properties.
  \begin{itemize}
    \item[\rm (1)]  $\hat{R}(z)$ is analytic in $\mathbb{C}\setminus \Sigma_{\hat{R}}$ with $\Sigma_{\hat{R}} = \partial U(0,\delta) \cup (i\mathbb{R}\setminus U(0,\delta))$.

    \item[\rm (2)]  $\hat{R}(z)$ satisfies the jump condition
      \begin{equation} \label{Rhatjump}
        \hat{R}_{+}(z) = \hat{R}_{-}(z)J_{\hat{R}}(z), \quad
        J_{\hat{R}}(z) =
        \left\{
          \begin{array}{cc}
            D^{-1}(t)\hat{P}^{(0)}(z)N^{-1}(z)D(t),  &  z\in \partial U(0,\delta),  \\
            D^{-1}(t)N(z)J_{S}(z)N^{-1}(z)D(t),  &  z\in \Sigma_{\hat{R}}\setminus \partial U(0,\delta).
          \end{array}
        \right.
      \end{equation}

    \item[\rm (3)]  As $z\to \infty$, we have
      \begin{equation}
        \hat{R}(z) = I+\frac{\hat{R}_{1}}{z}+O\left(\frac{1}{z^{2}}\right).
      \end{equation}
  \end{itemize}
\end{rhp}
\noindent For $z\in \Sigma_{\hat{R}}\setminus \partial U(0,\delta)$, we have from \eqref{Rhatjump}, \eqref{Sjump} and \eqref{defN} that
\begin{equation}\label{eq:hatJR}
  J_{\hat{R}}(z) = z^{-\frac{1}{4}\sigma_{3}}G
  \left(
    \begin{array}{cc}
      1 & 0 \\
      e^{\pm i\pi\alpha}(1+e^{z-t})e^{t-z+2ix\sqrt{z}-2d(z)} & 1
    \end{array}
  \right)G^{-1}z^{\frac{1}{4}\sigma_{3}}.
\end{equation}

To show that $J_{\hat{R}}$ tends to the identity matrix, we derive an estimate for $d(z)$.
\begin{pro}
  For $z\in i\mathbb{R}\setminus \{0\}$ and $t\in[M',cx^{2}]$ with a large enough constant $M'$ and  $0<c<\frac{\pi^{2}}{4}$, there exists some $c_{1}>0$ such that
  \begin{equation}\label{Reexp}
    \Re(t-z+2ix\sqrt{z}-2d(z)) < -c_{1}\sqrt{t}|z|^{\frac{1}{2}}\left(\frac{\pi}{2}\frac{x}{\sqrt{t}}-1\right).
  \end{equation}
\end{pro}
\begin{proof}
  From \eqref{defd} we have
  \begin{equation}
    \begin{aligned}
      d(z) &= \frac{1}{2\pi i}\int_{\mathbb{R}}\ln(1+e^{t-\zeta^{2}})\frac{\,d\zeta}{\zeta-\sqrt{z}}  \\
      &= \frac{1}{2\pi i}\int_{\mathbb{R}}\frac{2\zeta}{1+e^{\zeta^{2}-t}}\ln(\zeta-\sqrt{z})\,d\zeta  \\
      &= \frac{1}{2\pi i}\int_{\mathbb{R}}\frac{2t\zeta}{1+e^{t(\zeta^{2}-1)}}\ln(\sqrt{t}\zeta-\sqrt{z})\,d\zeta.
    \end{aligned}
  \end{equation}
  Replacing $(1+e^{t(\zeta^{2}-1)})^{-1}$ by $\chi_{(-1,1)}(\zeta)$ as $t\to +\infty$, we obtain
  \begin{equation}
    \begin{aligned}
      d(z) &= \frac{1}{2\pi i}\int_{-1}^{1}2t\zeta\ln(\sqrt{t}\zeta-\sqrt{z})\,d\zeta + O(1)   \\
      &= \frac{1}{2}(t-z) - \frac{\sqrt{t}\sqrt{z}}{\pi i} + \frac{t-z}{2\pi i}\ln\frac{\sqrt{t}-\sqrt{z}}{\sqrt{t}+\sqrt{z}} + O(1).
    \end{aligned}
  \end{equation}
  The error term is uniform for $z\in i\mathbb{R}\setminus\{0\}$.
  Thus, for $z\in i\mathbb{R}\setminus\{0\}$, we have
  \begin{equation}
    \Re(t-z+2ix\sqrt{z}-2d(z)) = -\sqrt{2}x|z|^{\frac{1}{2}} + \frac{\sqrt{2}}{\pi}\sqrt{t}|z|^{\frac{1}{2}}+\frac{1}{\pi}\Re\left(i(t-z)\ln\frac{\sqrt{t}-\sqrt{z}}{\sqrt{t}+\sqrt{z}}\right) + O(1).
  \end{equation}
  Define
  \begin{equation}
    \begin{aligned}\label{defUy}
      U(y) &= \Re\left(\frac{y^{2}+i}{y}\ln\frac{1-ye^{\frac{1}{4}\pi i}}{1+ye^{\frac{1}{4}\pi i}}\right)       \\
      &= \frac{y}{2}\ln\frac{y^{2}-\sqrt{2}y+1}{y^{2}+\sqrt{2}y+1} + \frac{1}{y}\left(\frac{\pi}{2}+\arctan\frac{y^{2}-1}{\sqrt{2}y}\right), \quad y>0.
    \end{aligned}
  \end{equation}
  Then we have
  \begin{equation}\label{Reexp1}
    \Re(t-z+2ix\sqrt{z}-2d(z)) = -\frac{2\sqrt{2}}{\pi}\sqrt{t}|z|^{\frac{1}{2}}\left(\frac{\pi}{2}\frac{x}{\sqrt{t}}-1+\frac{1}{2\sqrt{2}}\left(\sqrt{2}-U(t^{-\frac{1}{2}}|z|^{\frac{1}{2}})\right)\right) + O(1).
  \end{equation}
  From \eqref{defUy}, we have $U(0^{+})=\sqrt{2}$ and
  \begin{equation}
    U'(y) = \frac{1}{2}\ln\frac{y^{2}-\sqrt{2}y+1}{y^{2}+\sqrt{2}y+1} - \frac{1}{y^{2}}\left(\frac{\pi}{2}+\arctan\frac{y^{2}-1}{\sqrt{2}y}\right) + \frac{\sqrt{2}}{y}.
  \end{equation}
  Let $U_{1}(y)=y^{2}U'(y)$. Then we have $U_{1}(0^{+})=0$ and
  \begin{equation}
    U_{1}'(y) = y\ln\frac{y^{2}-\sqrt{2}y+1}{y^{2}+\sqrt{2}y+1} + 2\sqrt{2}\frac{y^{4}-y^{2}}{y^{4}+1}.
  \end{equation}
  Let $U_{2}(y) = \frac{1}{y}U_{1}'(y)$. Then we have
  \begin{equation}
    U_{2}'(y) = 4\sqrt{2}\frac{y^{4}+2y^{2}-1}{(y^{4}+1)^{2}}.
  \end{equation}
  Since $U_{2}(0^{+})=U_{2}(+\infty)=0$, we conclude that $U_{2}(y)<0$ for $y>0$. This implies $U_{1}'(y)<0$, and thus $U_{1}(y)<U_{1}(0^{+})=0$ for $y>0$. Therefore, we arrive at $U'(y)<0$, and consequently deduce that $U(y)<U(0^{+})=\sqrt{2}$ for $y>0$. Then from \eqref{Reexp1} we obtain \eqref{Reexp}.
\end{proof}

According to \eqref{eq:hatJR}  and \eqref{Reexp}, for $z\in \Sigma_{\hat{R}}\setminus \partial U(0,\delta)$, $J_{\hat{R}}$ decays exponentially to $I$ uniformly in the considered regime $t\in[M',cx^{2}]$ with $0<c<\frac{\pi^{2}}{4}$.
This, together with \eqref{JRhat}, implies  that $\hat{R}(z)$ satisfies a small-norm RH problem. Then, standard arguments (see \cite{D, DZ}) give
\begin{equation}\label{Rhatdecay}
  \hat{R}(z) = I + O\left(\frac{1}{x(1+|z|)}\right)
\end{equation}
 as $x\to\infty$ uniformly for $t\in[M',cx^{2}]$.

\section{Large $t$ asymptotics of $\Psi(z)$ for $\frac{\pi}{2}\frac{x}{\sqrt{t}}$ on any compact subinterval of $(0,1)$}\label{sec:large t}
In this section, we carry out the RH analysis of $\Psi(z)$ as $t\to +\infty$ for $\frac{\pi}{2}\frac{x}{\sqrt{t}}$ on any compact subinterval of $(0,1)$.

\subsection{Scaling: $\Psi \to T$}

First, we scale $\Psi(z)$. Define
\begin{equation}\label{defT}
  T(z)=t^{\frac{1}{4}\sigma_{3}}x^{\frac{1}{2}\sigma_{3}}\Psi(x^{2}tz).
\end{equation}
Then $T(z)$ satisfies the following RH problem.
\begin{rhp}
  The function $T(z)$ satisfies the following properties.
  \begin{itemize}
    \item[\rm (1)] $T(z)$ is analytic in $\mathbb{C}\setminus[0,+\infty )$.

    \item[\rm (2)] $T(z)$ satisfies the jump condition
      \begin{equation}\label{largetTjump}
        T_{+}(z) = T_{-}(z)J_{T}(z),\quad
        J_{T}(z) =
        \left(
          \begin{array}{cc}
            e^{-i\pi \alpha} & 1-\sigma(tz,t) \\
            0  &  e^{i\pi \alpha}
          \end{array}
        \right),\quad z>0.
      \end{equation}

    \item[\rm (3)] As $z\to \infty$, we have
      \begin{equation}\label{largetTinfty}
        T(z) = \left(I+O\left(\frac{1}{z}\right)\right)z^{-\frac{1}{4}\sigma_{3}}Ge^{-ix\sqrt{t}\sqrt{z}\sigma_{3}}\times \left\{
        \begin{array}{ll}
          \left(
            \begin{array}{cc}
              1 & 0\\
              e^{-i\pi\alpha} & 1
            \end{array}
          \right), & 0<\arg z<\frac{\pi}{2}, \\

          I, & \frac{\pi}{2} <\arg z<\frac{3}{2}\pi, \\

          \left(
            \begin{array}{cc}
              1 & 0\\
              -e^{i\pi\alpha} & 1
            \end{array}
          \right), & \frac{3}{2}\pi<\arg z<2\pi.
        \end{array}
        \right.
      \end{equation}

    \item[\rm (4)] As $z\to 0$, $T(z)$ has the same asymptotic behavior as $\Psi(z)$.

  \end{itemize}
\end{rhp}

\subsection{Transformation: $T\to S$}

Based on \eqref{JumpFactor}, we introduce the following transformation
\begin{equation}\label{deflargetS}
  S(z)=T(z)
  \left\{
    \begin{array}{cc}
      \left(
        \begin{array}{cc}
          1 & 0\\
          -e^{-i\pi\alpha}\frac{1}{1-\sigma(tz,t)} & 1
        \end{array}
      \right), &  \arg (z-z_{0}) \in(0,\frac{\pi}{2}),   \\

      I, &  \arg (z-z_{0}) \in(\frac{\pi}{2},\frac{3\pi}{2}),         \\ 

      \left(
        \begin{array}{cc}
          1 & 0\\
          e^{i\pi\alpha}\frac{1}{1-\sigma(tz,t)}& 1
        \end{array}
      \right), &   \arg (z-z_{0}) \in(\frac{3\pi}{2},2\pi).
    \end{array}
  \right.
\end{equation}
The critical point $z_{0}>0$ will be determined later. 

\begin{figure}[h]
  \centering
  \includegraphics[width=0.4\textwidth]{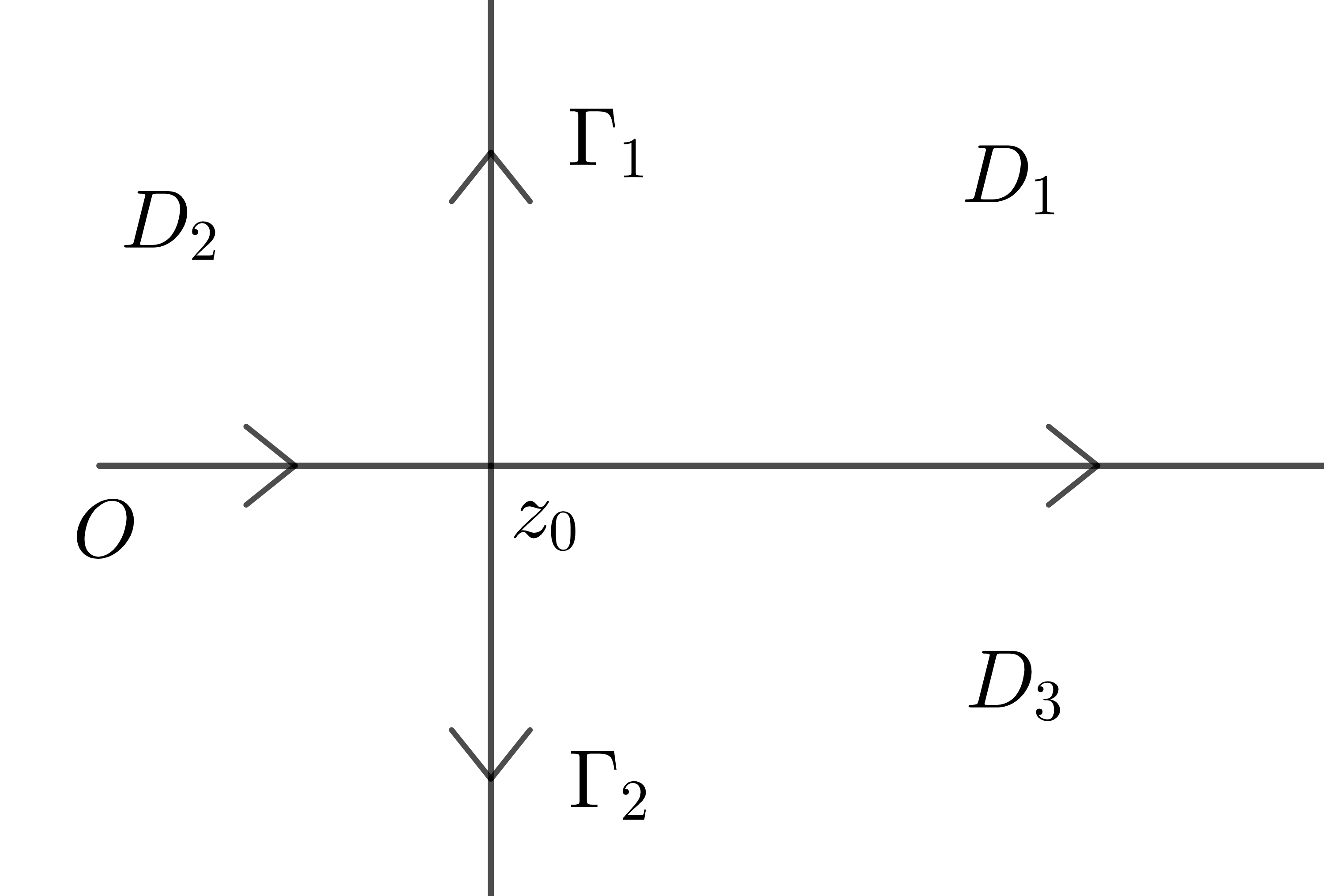}
  \caption{Jump contours and regions for the RH problem for $S(z)$ \label{largetScontours}}
\end{figure}

\begin{rhp} \label{RHPStilde}
  The function $S(z)$ satisfies the following properties.
  \begin{itemize}
    \item[\rm (1)]  $S(z)$ is analytic in $\mathbb{C}\setminus\Sigma_{S}$ with $\Sigma_{S}=[0,+\infty)\cup \{\Re z=z_{0}\}$; see Figure \ref{largetScontours}.

    \item[\rm (2)]  $S(z)$ satisfies the jump condition
      \begin{equation} \label{Stildejump}
        S_{+}(z) = S_{-}(z)
        \left\{
          \begin{array}{cc}
            \left(
              \begin{array}{cc}
                1 & 0 \\
                e^{-i\pi\alpha}\frac{1}{1-\sigma(tz,t)} & 1
              \end{array}
            \right),  &  z\in \Gamma_{1},  \\

            \left(
              \begin{array}{cc}
                1 & 0\\
                e^{i\pi\alpha}\frac{1}{1-\sigma(tz,t)} & 1
              \end{array}
            \right),  &  z\in \Gamma_{2},  \\

            \left(
              \begin{array}{cc}
                e^{-i\pi \alpha} & 1-\sigma(tz,t) \\
                0  & e^{i\pi\alpha}
              \end{array}
            \right),  &  z\in (0,z_{0}), \\

            \left(
              \begin{array}{cc}
                0  &  1-\sigma(tz,t)\\
                -\frac{1}{1-\sigma(tz,t)}  &  0
              \end{array}
            \right),  &  z\in (z_{0},+\infty).
          \end{array}
        \right.
      \end{equation}

    \item[\rm (3)]  As $z\to \infty$, we have
      \begin{equation}
        S(z)=\left(I+O\left(\frac{1}{z}\right)\right)z^{-\frac{1}{4}\sigma_{3}}Ge^{-ix\sqrt{t}\sqrt{z}\sigma_{3}}.
      \end{equation}

    \item[\rm (4)]  As $z\to 0$, $S(z)$ has the same asymptotic behavior as $\Psi(z)$.

  \end{itemize}
\end{rhp}

\subsection{Construction of $g$-function and normalization: $S\to A$}

To normalize the RH problem at infinity, we introduce the transformation
\begin{equation}\label{defA}
  A(z)=\left(
    \begin{array}{cc}
      1 & 0\\
      -ig_{1}(x,t) & 1
    \end{array}
  \right)
  S(z)e^{-g(z)\sigma_{3}},
\end{equation}
where the $g$-function satisfies the boundary condition
\begin{equation}
  g(z) = -ix\sqrt{t}\sqrt{z} + O\left(\frac{1}{\sqrt{z}}\right), \quad z\to \infty,
\end{equation}
and
\begin{equation}
  g_{1}(x,t) = \lim_{z\to \infty}\left(\sqrt{z}\left(g(z)+ix\sqrt{t}\sqrt{z}\right)\right).
\end{equation}
To simplify the jump condition, we also require that $g(z)$ is analytic in $\mathbb{C}\setminus [z_{0},+\infty)$, and satisfies the jump condition
\begin{equation}\label{gjump}
  g_{+}(z) + g_{-}(z) = -\ln(1-\sigma(tz,t)),\quad z>z_{0}.
\end{equation}
From the above conditions on $g(z)$, we obtain by the Sokhotski-Plemelj formula that
\begin{equation}\label{geq}
  g(z) = \sqrt{z-z_{0}} \left(-ix\sqrt{t} - \frac{1}{2\pi i}\int_{z_{0}}^{+\infty}\frac{\ln (1-\sigma(t\zeta,t))}{\sqrt{\zeta-z_{0}}}\frac{d\zeta}{\zeta-z}\right).
\end{equation}
Define
\begin{equation}\label{defphi}
  \phi(z) = g(z) + \frac{1}{2}\ln(1-\sigma(tz,t)).
\end{equation}
For later use, we note that the above definitions of $g(z)$ and $\phi(z)$ can be extended to the case where $z_{0}\leqslant 0$.
From \eqref{defA}-\eqref{gjump} and \eqref{defphi}, it follows that $A(z)$ satisfies the following RH problem.
\begin{rhp} \label{RHPA}
  The function $A(z)$ satisfies the following properties.
  \begin{itemize}
    \item[\rm (1)]  $A(z)$ is analytic in $\mathbb{C}\setminus \Sigma_{A}$ with $\Sigma_{A} = [0,+\infty)\cup \{\Re z = z_{0}\}$.

    \item[\rm (2)]  $A(z)$ satisfies the jump condition
      \begin{equation} \label{Ajump}
        A_{+}(z) = A_{-}(z)J_{A}(z),\quad
        J_{A}(z) =
        \left\{
          \begin{array}{cc}
            \left(
              \begin{array}{cc}
                1 & 0 \\
                e^{-i\pi\alpha}e^{-2\phi(z)} & 1
              \end{array}
            \right),  &  z\in \Gamma_{1},  \\

            \left(
              \begin{array}{cc}
                1 & 0\\
                e^{i\pi\alpha}e^{-2\phi(z)} & 1
              \end{array}
            \right),  &  z\in \Gamma_{2},  \\

            \left(
              \begin{array}{cc}
                e^{-i\pi \alpha} & e^{2\phi(z)} \\
                0 & e^{i\pi \alpha}
              \end{array}
            \right),  &  z\in (0,z_{0}),  \\

            \left(
              \begin{array}{cc}
                 0 &  1  \\
                -1  &  0
              \end{array}
            \right),  &  z\in (z_{0},+\infty).
          \end{array}
        \right.
      \end{equation}

    \item[\rm (3)]  As $z\to \infty$, we have
      \begin{equation}
        A(z) = \left(I+O\left(\frac{1}{z}\right)\right)z^{-\frac{1}{4}\sigma_{3}}G.
      \end{equation}

    \item[\rm (4)]  As $z\to 0$, $A(z)$ has the same asymptotic behavior as $\Psi(z)$.

  \end{itemize}
\end{rhp}

\noindent Here, we choose $z_{0}$ such that
\begin{equation}\label{defz0}
  \frac{1}{2\pi}\int_{z_{0}}^{+\infty}\frac{\ln(1-\sigma(t\zeta,t))-\ln(1-\sigma(tz_{0},t))}{(\zeta-z_{0})^{3/2}}\,d\zeta = x\sqrt{t}.
\end{equation}
Then from \eqref{geq} and \eqref{defphi}, the functions $g(z) = g(z,z_{0})$ and $\phi(z) = \phi(z,z_{0})$ are related to $\tilde{g} (\lambda,\lambda_{0})$ and $\tilde{\phi}(\lambda,\lambda_{0})$ defined in \cite[(5.14),(5.17)]{X} for $z_0>0$ by the following formulas:
\begin{equation}\label{gre}
  g(z,z_{0}) = -\tilde{g}(\sqrt{z},\sqrt{z_{0}})-\frac{1}{2}\ln(1-\sigma(tz_{0},t)),\quad \phi(z,z_{0}) = -\tilde{\phi}(\sqrt{z},\sqrt{z_{0}}).
\end{equation}
Following the analysis in \cite{X}, we derive the properties of $g(z)$ and $\phi(z)$.
\begin{pro}
  Suppose that $\frac{\pi}{2}\frac{x}{\sqrt{t}}$ lies in any compact subinterval of $(0,+\infty)$. We have the following  properties.
  \begin{itemize}
  \item[\rm (1)]There exists a unique solution $z_{0}$ to the equation \eqref{defz0}. As $t\to +\infty$, $z_{0}$ admits the following asymptotic expansion
  \begin{equation}\label{z0}
    z_{0} = 1-\frac{\pi^{2}}{4}\frac{x^{2}}{t}+O\left(\frac{1}{t^{2}}\right),
  \end{equation}
 where the error term is uniform for $\frac{\pi}{2}\frac{x}{\sqrt{t}}$ on any compact subinterval of $(0,+\infty)$.

  \item[\rm (2)]As $z\to \infty$, we have
  \begin{equation}\label{ginfinite}
    g(z) = -ix\sqrt{t}\sqrt{z} + \frac{g_{1}(x,t)}{\sqrt{z}} + O\left(\frac{1}{z^{3/2}}\right),
  \end{equation}
  where
  \begin{equation}\label{g1larget}
    g_{1}(x,t) = \frac{1}{2}ix\sqrt{t}z_{0} + \frac{2it}{3\pi}(1-z_{0})^{\frac{3}{2}} + O\left(\frac{1}{t}\right), \quad t\to +\infty.
  \end{equation}

  \item[\rm (3)]As $z\to z_{0}$, we have
  \begin{equation}\label{philocal}
    \phi(z) = c_{2}(t)(z-z_{0})^{\frac{3}{2}}(1 + O(z-z_{0})),
  \end{equation}
  where
  \begin{equation}\label{c2larget}
    c_{2}(t) = -\frac{2it}{3\pi\sqrt{1-z_{0}}}+O\left(\frac{1}{t}\right).
  \end{equation}
  The error term is uniform for $\frac{\pi}{2}\frac{x}{\sqrt{t}}$ on any compact subinterval of $(0,+\infty)$.

  \item[\rm (4)]For $z_{0}=z_{0}(x,t)>0$, there exists some constant $c>0$ such that
  \begin{equation}\label{Rephismall}
    \phi(z)\leqslant -ct|z_{0}-z|^{\frac{3}{2}}, \quad z\in (0,z_{0}).
  \end{equation}

  \item[\rm (5)]There exists some constant $c>0$ such that
  \begin{equation}\label{Rephi}
    \Re \phi(z)\geqslant ct\frac{|z-z_{0}|^{\frac{3}{2}}}{(|z|^{\frac{1}{2}}+1)^{2}}, \quad \Re z = z_{0}.
  \end{equation}

  \end{itemize}
\end{pro}

\begin{rem}\label{rem:z_0}
  In the above properties, we allow $\frac{\pi}{2}\frac{x}{\sqrt{t}}\geq 1$, which corresponds to $z_{0}\leq 0$.
 For  $\frac{\pi}{2}\frac{x}{\sqrt{t}}$ on any compact subinterval of $(0,1)$ considered  in this section, we have $z_{0}>0$, while the extended case $z_{0}\leqslant 0$ will be used in the next section.
  For $z_{0}>0$, these properties follow directly from
  \eqref{gre} and the properties of $\tilde{g}$ and $\tilde{\phi}$ given in \cite[Section 5.4]{X}. The proofs for the case $z_{0}\leqslant 0$ are completely analogous and are therefore omitted here.
\end{rem}

\subsection{Transformation: $A\to B$}
\begin{figure}[h]
  \centering
  \includegraphics[width=0.4\textwidth]{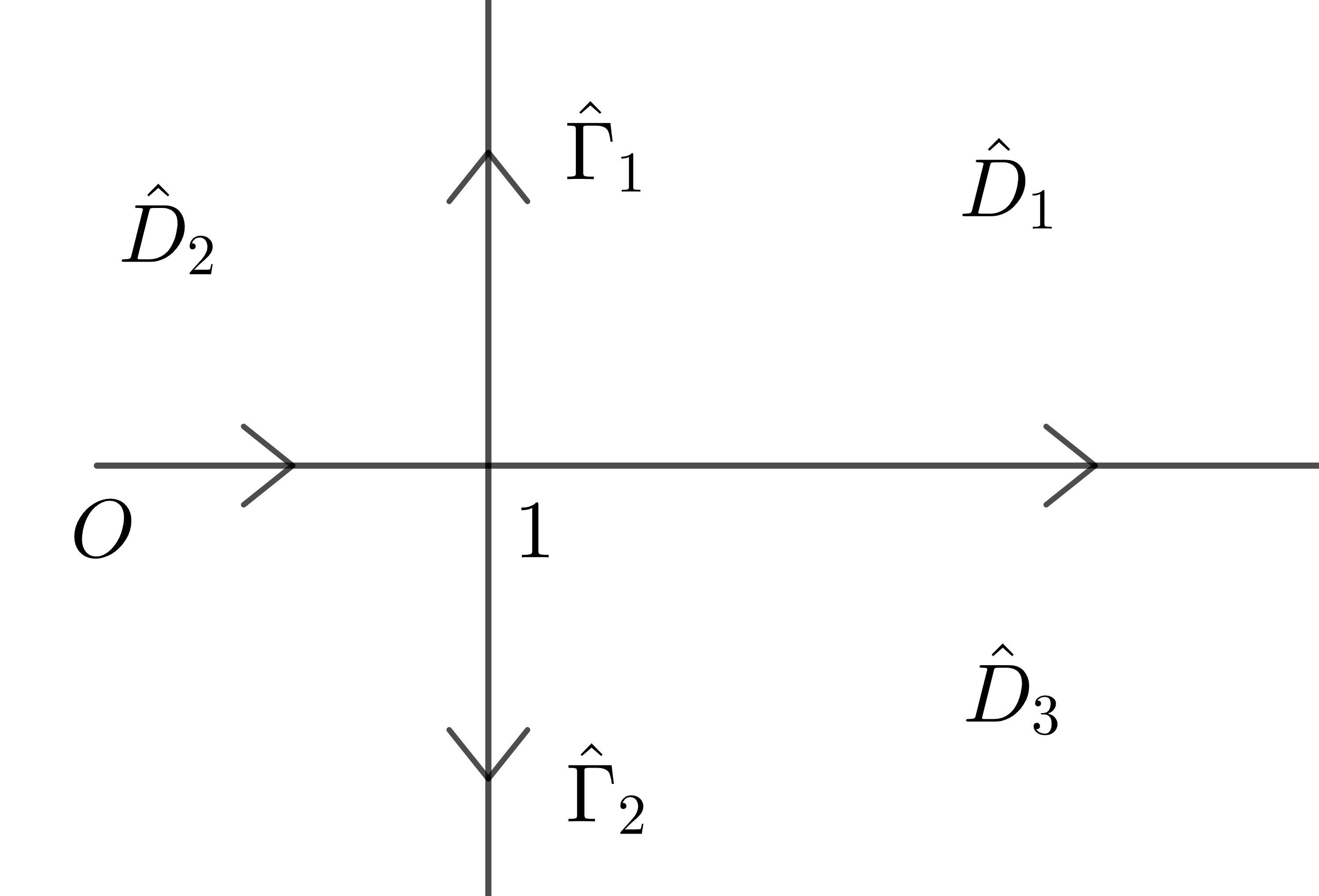}
  \caption{Jump contours and regions for the RH problem for $B(z)$ \label{Bcontours}}
\end{figure}

For the convenience of later computation, we fix the endpoint by introducing the following transformation
\begin{equation}\label{defB}
  B(z) = z_{0}^{\frac{1}{4}\sigma_{3}}A(z_{0}z),
\end{equation}
where $z_0>0$ as mentioned in Remark \ref{rem:z_0}.
Then $B(z)$ satisfies the following RH problem.
\begin{rhp} \label{RHPB}
  The function $B(z)$ satisfies the following properties.
  \begin{itemize}
    \item[\rm (1)]  $B(z)$ is analytic in $\mathbb{C}\setminus\Sigma_{B}$ with $\Sigma_{B} = [0,+\infty)\cup \{\Re z=1\}$; see Figure \ref{Bcontours}.

    \item[\rm (2)]  $B(z)$ satisfies the jump condition
      \begin{equation} \label{Bjump}
        B_{+}(z) = B_{-}(z)J_{B}(z),\quad
        J_{B}(z) =
        \left\{
          \begin{array}{cc}
            \left(
              \begin{array}{cc}
                1 & 0 \\
                e^{-i\pi\alpha}e^{-2\phi(z_{0}z)} & 1
              \end{array}
            \right),  &  z\in \hat{\Gamma}_{1} ,  \\

            \left(
              \begin{array}{cc}
                1 & 0\\
                e^{i\pi\alpha}e^{-2\phi(z_{0}z)} & 1
              \end{array}
            \right),  &  z\in \hat{\Gamma}_{2},   \\

            \left(
              \begin{array}{cc}
                e^{-i\pi \alpha} & e^{2\phi(z_{0}z)} \\
                0 & e^{i\pi \alpha}
              \end{array}
            \right),  &  z\in (0,1),  \\

            \left(
              \begin{array}{cc}
                0  &  1  \\
                -1  &  0
              \end{array}
            \right),  &  z\in (1,+\infty).
          \end{array}
        \right.
      \end{equation}

    \item[\rm (3)]  As $z\to \infty$, we have
      \begin{equation}
        B(z)=\left(I+O\left(\frac{1}{z}\right)\right)z^{-\frac{1}{4}\sigma_{3}}G.
      \end{equation}

    \item[\rm (4)]  As $z\to 0$, $B(z)$ has the same asymptotic behavior as $\Psi(z)$.

  \end{itemize}
\end{rhp}

\subsection{Global parametrix}
We look for a global parametrix $P^{(\infty)}(z)$ that solves the following RH problem.

\begin{rhp}
  The function $P^{(\infty)}(z)$ satisfies the following properties.
  \begin{itemize}
    \item[\rm (1)] $P^{(\infty)}(z)$ is analytic in $\mathbb{C}\setminus [0,+\infty)$.

    \item[\rm (2)]$P^{(\infty)}(z)$ satisfies the jump condition
    \begin{equation}\label{Pglobaljump}
      P^{(\infty)}_{+}(z)=P^{(\infty)}_{-}(z)
        \left\{
          \begin{array}{cc}
            \left(
              \begin{array}{cc}
                e^{-i\pi\alpha} & 0 \\
                0  &  e^{i\pi\alpha}
              \end{array}
            \right),  &  z\in (0,1) ,  \\

            \left(
              \begin{array}{cc}
                0  &  1  \\
                -1  &  0
              \end{array}
            \right),  &  z\in (1,+\infty).
          \end{array}
        \right.
    \end{equation}

    \item[\rm (3)]As $z\to \infty$, we have
    \begin{equation}
      P^{(\infty)}(z) = \left(I+\frac{P^{(\infty)}_{1}}{z}+O\left(\frac{1}{z^{2}}\right)\right)z^{-\frac{1}{4}\sigma_{3}}G.
    \end{equation}
  \end{itemize}
\end{rhp}

It is known (see e.g., \cite[Section 2.4.1]{IKO2}) that a solution to the above RH problem is given by
\begin{equation}\label{largetglobal}
  P^{(\infty)}(z)=
  \left(
    \begin{array}{cc}
      1  &  0\\
      -\alpha  &  1
    \end{array}
  \right)
  (z-1)^{-\frac{1}{4}\sigma_{3}}Gh(z)^{\sigma_{3}},
\end{equation}
where
\begin{equation}\label{defh}
  h(z) = \left(\frac{\sqrt{z-1}-i}{\sqrt{z-1}+i}\right)^{\frac{\alpha}{2}}
\end{equation}
with the branches chosen so that
\begin{equation}
  0<\arg (z-1)<2\pi,\quad -\pi<\arg\left(\frac{\sqrt{z-1}-i}{\sqrt{z-1}+i}\right)<\pi.
\end{equation}
A direct computation shows that
\begin{equation}\label{Pinfty112}
  (P^{(\infty)}_{1})_{12}=\alpha.
\end{equation}

\subsection{Local parametrix near $z=1$}
In this section we seek a local parametrix $P^{(1)}(z)$ defined in $U(1,\delta)$ with some $\delta\in(0,\frac{1}{4})$, which satisfies the following RH problem.

\begin{rhp} \label{RHPP1}
  The function $P^{(1)}(z)$ satisfies the following properties.
  \begin{itemize}
    \item[\rm (1)]  $P^{(1)}(z)$ is analytic in $U(1,\delta)\setminus \Sigma_{B}$.

    \item[\rm (2)]  $P^{(1)}(z)$ satisfies the same jump condition as $B(z)$ on $U(1,\delta)\cap \Sigma_{B}$.

    \item[\rm (3)]  As $t\to +\infty$, we have
      \begin{equation}\label{largetRjumpdecay}
        P^{(1)}(z)P^{(\infty)}(z)^{-1} = I + O\left(\frac{1}{t}\right)
      \end{equation}
      uniformly for $z\in \partial U(1,\delta)$.

  \end{itemize}
\end{rhp}

To construct the local parametrix, we first define
\begin{equation}\label{deff1}
  f(z) = \left(\frac{3}{2}i\phi(z_{0}z)\right)^{\frac{2}{3}},
\end{equation}
where the branch is chosen such that $f(z)$ is a conformal mapping in $U(1,\delta)$. From \eqref{philocal}, we have
\begin{equation}\label{f11}
  f(z) \sim (\frac{3}{2}ic_{2}(t))^{\frac{2}{3}}z_{0}(z-1),\quad z\to 1.
\end{equation}
From \eqref{c2larget}, we see that as $t\to +\infty$, the coefficient
\begin{equation}
  (\frac{3}{2}ic_{2}(t))^{\frac{2}{3}}z_{0} \sim \pi^{-\frac{2}{3}}(1-z_{0})^{-\frac{1}{3}}z_{0}t^{\frac{2}{3}}\to +\infty
\end{equation}
in the considered regime.

Then, a solution to the above RH problem is given by
\begin{equation}\label{largetlocal}
  P^{(1)}(z) = E_{2}(z)\sigma_{3}\Phi^{(\Ai)}(-f(z))\sigma_{3}e^{\mp \frac{i}{2}\pi \alpha\sigma_{3}} e^{-\phi(z_{0}z)\sigma_{3}}, \quad \pm \Im z > 0,
\end{equation}
with
\begin{equation}\label{E2}
  E_{2}(z) = P^{(\infty)}(z)e^{\pm \frac{i}{2}\pi \alpha\sigma_{3}}e^{\frac{\pi}{4} i}\frac{1}{\sqrt{2}}
  \left(
    \begin{array}{cc}
      -i & i  \\
       1 & 1
    \end{array}
  \right)
  f(z)^{\frac{1}{4}\sigma_{3}}, \quad \pm \Im z > 0,
\end{equation}
and $\Phi^{(\Ai)}(z)$ is defined in \eqref{Airymodel}.
It follows from \eqref{Pglobaljump} and \eqref{f11} that $E_{2}(z)$ is analytic in $U(1,\delta)\setminus \{1\}$.
From \eqref{defh}, we see that $|h(1)|=1$. Therefore, we have from \eqref{largetglobal} that $E_{2}(z) = O((z-1)^{-\frac{1}{2}})$ as $z\to 1$. Hence $z=1$ is a removable singularity and $E_{2}(z)$ is analytic in $U(1,\delta)$.
Then it follows from \eqref{Airyjump} that $P^{(1)}(z)$ satisfies the same jump condition as $B(z)$ on $U(1,\delta)\cap \Sigma_{B}$ as in \eqref{Bjump}.
The condition \eqref{largetRjumpdecay} follows from \eqref{Airyinfty}, \eqref{largetglobal} and \eqref{f11}. Therefore, $P^{(1)}(z)$ satisfies RH problem \ref{RHPP1}.

\subsection{Local parametrix near $z=0$}
In $U(0,\delta)$, we define a local parametrix as follows:
\begin{equation}
  P^{(0)}(z) = P^{(\infty)}(z)\left(
    \begin{array}{cc}
      1 & \frac{e^{i\pi\alpha}z^{-\alpha}}{2\pi i}\int_{0}^{2\delta}w^{\alpha}e^{2\phi(z_0w)}\frac{dw}{w-z}\\
      0 & 1
    \end{array}
  \right),
\end{equation}
where $\arg z\in(0,2\pi)$. Then, by the Sokhotski--Plemelj formula, $P^{(0)}(z)$ satisfies the same jump condition as $B(z)$ in $U(0,\delta)$. Moreover, it follows from \eqref{Rephismall} that
\begin{equation}
  P^{(0)}(z)P^{(\infty)}(z)^{-1} = I + O(e^{-ct})
\end{equation}
for some $c>0$. The error term is uniform for $\frac{\pi}{2}\frac{x}{\sqrt{t}}$ on any compact subinterval of $(0,1)$.

\subsection{Small-norm RH problem}
Define
\begin{equation}\label{deflargetR}
  R(z)=
  \left\{
    \begin{array}{cc}
      B(z)P^{(\infty)}(z)^{-1},  &  |z-1|>\delta,|z|>\delta\\
      B(z)P^{(1)}(z)^{-1},  &  |z-1|<\delta, \\
      B(z)P^{(0)}(z)^{-2}, & |z|<\delta.
    \end{array}
  \right.
\end{equation}
Then, $R(z)$ satisfies the following RH problem.
\begin{rhp} \label{RHPlargetR}
  The function $R(z)$ satisfies the following properties.
  \begin{itemize}
    \item[\rm (1)]  $R(z)$ is analytic in $\mathbb{C}\setminus \Sigma_{R}$ with $\Sigma_{R} = \partial U(1,\delta) \cup\partial U(0,\delta)\cup (\delta,1-\delta) \cup (\{\Re z=1\}\setminus U(1,\delta))$.

    \item[\rm (2)]  $R(z)$ satisfies the jump condition
      \begin{equation} \label{Rlargrtjump}
        \begin{array}{cc}
          R_{+}(z) = R_{-}(z)J_{R}(z),\\
          J_{R}(z) =
        \left\{
          \begin{array}{cc}
            P^{(1)}(z)P^{(\infty)}(z)^{-1},  &  z\in \partial U(1,\delta),  \\
            P^{(0)}(z)P^{(\infty)}(z)^{-1},  &  z\in \partial U(0,\delta),\\
            P_{-}^{(\infty)}(z)J_{B}(z)P_{+}^{(\infty)}(z)^{-1},  &  z\in \Sigma_{R}\setminus (\partial U(1,\delta)\cup\partial U(0,\delta)).
          \end{array}
        \right.
        \end{array}
      \end{equation}

    \item[\rm (3)]  As $z\to \infty$, we have
      \begin{equation}
        R(z) = I + \frac{R_{1}}{z} + O\left(\frac{1}{z^{2}}\right).
      \end{equation}

  \end{itemize}
\end{rhp}
From \eqref{largetRjumpdecay}, \eqref{largetglobal} and \eqref{Bjump}, we obtain
\begin{equation}
  J_{R}(z) = I + O\left(\frac{1}{t(1+|z|)}\right).
\end{equation}
The error term is uniform for $z\in \Sigma_{R}$. Standard arguments (see \cite{D, DZ}) show that
\begin{equation}\label{largetRdecay}
  R(z) = I + O\left(\frac{1}{t(1+|z|)}\right),
\end{equation}
as $t\to+\infty$, where the error term is uniform for $z\in \mathbb{C}\setminus\Sigma_{R}$ and $\frac{\pi}{2}\frac{x}{\sqrt{t}}$ on any compact subinterval of $(0,1)$.

\section{Large $t$ asymptotics of $\Psi(z)$ as $\frac{\pi}{2}\frac{x}{\sqrt{t}}\to 1$}\label{sec:transition}
In this section, we consider the asymptotic analysis for $\Psi(z)$ as $t\to +\infty$, $x\to +\infty$ such that $t^{\frac{2}{3}}\left(\frac{\pi}{2}\frac{x}{\sqrt{t}}-1\right)$ is bounded.
The first few transformations $\Psi\to T\to S \to A$ are the same as in \eqref{defT}, \eqref{deflargetS}, \eqref{defA}. In the regime considered here, $z_{0}\to 0$ as $t\to +\infty$, and $z_{0}$ is not always positive. For $z_{0}> 0$, $A(z)$ satisfies RH problem \ref{RHPA}. For $z_{0}\leqslant 0$, $A(z)$ satisfies the following RH problem.
\begin{rhp} \label{RHPA-}
  The function $A(z)$ satisfies the following properties.
  \begin{itemize}
    \item[\rm (1)]  $A(z)$ is analytic in $\mathbb{C}\setminus \Sigma_{A}$ with $\Sigma_{A} = [z_{0},+\infty) \cup \{\Re z = z_{0}\}$.

    \item[\rm (2)]  $A(z)$ satisfies the jump condition
    \begin{equation} \label{A-jump}
      A_{+}(z) = A_{-}(z)J_{A}(z),\quad
      J_{A}(z) =
      \left\{
        \begin{array}{cc}
          \left(
            \begin{array}{cc}
              1 &  0\\
              e^{-i\pi\alpha}e^{-2\phi(z)} & 1
            \end{array}
          \right),  &  \arg (z-z_{0}) = \frac{\pi}{2},  \\

          \left(
            \begin{array}{cc}
              1 & 0\\
              e^{i\pi\alpha}e^{-2\phi(z)} & 1
            \end{array}
          \right),  &  \arg (z-z_{0}) = -\frac{\pi}{2},  \\

          \left(
            \begin{array}{cc}
              e^{2\phi_{-}(z)} & 0 \\
              -\cos(\pi\alpha)  &  e^{2\phi_{+}(z)}
            \end{array}
          \right),  &  z\in (z_{0},0),  \\

          \left(
            \begin{array}{cc}
              0  &  1  \\
              -1  &  0
            \end{array}
          \right),  &  z\in (0,+\infty).
        \end{array}
      \right.
    \end{equation}

    \item[\rm (3)]  As $z\to \infty$, we have
    \begin{equation}
      A(z) = \left(I+O\left(\frac{1}{z}\right)\right)z^{-\frac{1}{4}\sigma_{3}}G.
    \end{equation}

    \item[\rm (4)] The asymptotic behavior of $A(z)$ at $z=0$ is determined by the transformations \eqref{defT}, \eqref{deflargetS}, \eqref{defA} and the asymptotic behavior of $\Psi(z)$ in \eqref{Psi0}.
  \end{itemize}
\end{rhp}

\subsection{Parametrices}
The global parametrix is defined as
\begin{equation}\label{tranglobal}
  N(z) = z^{-\frac{1}{4}\sigma_{3}}G.
\end{equation}
We seek a local parametrix defined in $U(0,\delta)$ for some constant $\delta\in(0,1)$. It follows from \eqref{z0} that for sufficiently large $t$, $z_{0}\in U(0,\delta)$. We seek a local parametrix that satisfies the following RH problem.
\begin{rhp}\label{RHPtranlocal}
  The function $P(z)$ satisfies the following properties.
  \begin{itemize}
    \item[\rm (1)]  $P(z)$ is analytic in $U(0,\delta)\setminus \Sigma_{A}$.

    \item[\rm (2)]  $P(z)$ satisfies the same jump condition as $A(z)$ on $U(0,\delta)\cap \Sigma_{A}$.

    \item[\rm (3)]  As $t\to +\infty$, we have
      \begin{equation}\label{tranRjumpdecay}
        P(z)N^{-1}(z) = I + O(t^{-\frac{1}{3}})
      \end{equation}
      uniformly for $z\in \partial U(0,\delta)$.

  \end{itemize}
\end{rhp}
\noindent Based on \eqref{Ajump}, \eqref{A-jump} and \eqref{philocal}, we define
\begin{equation}\label{defrhotilde}
  \rho(z) = \left(\frac{3}{2}i\phi(z)\right)^{\frac{2}{3}}- \left(\frac{3}{2}i\phi_{+}(0)\right)^{\frac{2}{3}},
\end{equation}
where the branches are chosen such that as $z\to 0$,
\begin{equation}\label{rhoas}
  \rho(z) = c_{3}(t)z(1+O(z))
\end{equation}
with
\begin{equation}
  c_{3}(t) = \left(\frac{t}{\pi}\right)^{\frac{2}{3}}\left(1+O\left(\frac{1}{t}\right)\right).
\end{equation}
For sufficiently large $t$, $\rho(z)$ is a conformal mapping in $U(0,\delta)$ and $z_{0}\in U(0,\delta)$.
Let
\begin{equation}\label{defsxt}
  s(x,t) = -\left(\frac{3}{2}i\phi_{+}(0)\right)^{\frac{2}{3}} \in \mathbb{R}.
\end{equation}
From \eqref{defrhotilde} and \eqref{philocal} we have
\begin{equation}
  -\frac{2}{3}i(\rho(z)-s(x,t))^{\frac{3}{2}}=\phi(z)
\end{equation}
and
\begin{equation}\label{sxtasymp}
  s(x,t) = (\frac{3}{2}ic_{2}(t))^{\frac{2}{3}}z_{0}(1+O(t^{-1})) = -2\left(\frac{t}{\pi}\right)^{\frac{2}{3}}\left(\frac{\pi}{2}\frac{x}{\sqrt{t}}-1\right) + O(t^{-\frac{2}{3}}).
\end{equation}
We define the local parametrix in $U(0,\delta)$ as follows:
\begin{equation}\label{defP}
  P(z) = E(z)\sigma_{3}\Phi^{(P_{34})}(-\rho(z),s(x,t))\sigma_{3}C(z)e^{-\phi(z)\sigma_{3}},
\end{equation}
where $\Phi^{(P_{34})}(z,s)$ is defined in Appendix \ref{P34parametrix},
\begin{equation}
  E(z) = z^{-\frac{1}{4}\sigma_{3}}e^{-\frac{1}{4}\sigma_3}\rho(z)^{\frac{1}{4}\sigma_{3}},
\end{equation}
and $C(z)$ is a piecewise constant function depending only on $\alpha$
that makes the jump of $P(z)$ matches the jump of $A(z)$ in $U(0,\delta)$.
From \eqref{geq}, \eqref{defphi} and \eqref{defrhotilde}, it is seen that $E(z)$ is analytic in $U(0,\delta)$. Therefore, it follows from \eqref{P34jump} that the $P(z)$ satisfies the same jump condition as $A(z)$ in \eqref{Ajump} and \eqref{A-jump} for $z\in U(0,\delta)\cap \Sigma_{A}$.
From \eqref{defP}, \eqref{P34infty} and \eqref{rhoas}, we have for $z\in\partial U(0,\delta)$,
\begin{equation}\label{tranRlocaljump}
  P(z)N^{-1}(z) = E(z) \left(I + \frac{\Phi^{(P_{34})}_{1}(s(x,t))}{-\rho(z)} + O\left(\frac{1}{\rho^{2}(z)}\right)\right)E^{-1}(z) = I + O(t^{-\frac{1}{3}}).
\end{equation}
Hence, $P(z)$ solves  RH problem \ref{RHPtranlocal}.

\subsection{Small-norm RH problem}\label{transmallnorm}
Define
\begin{equation}\label{deftranR}
  R(z) = \left\{
    \begin{array}{cc}
      A(z)N^{-1}(z), & |z|>\delta,  \\
      A(z)P^{-1}(z), & |z|<\delta.
    \end{array}
  \right.
\end{equation}
\begin{rhp}\label{RHPtranR}
  The function $R(z)$ satisfies the following properties.
  \begin{itemize}
    \item[\rm (1)]  $R(z)$ is analytic in $\mathbb{C}\setminus \Sigma_{R}$ with $\Sigma_{R} = \partial U(0,\delta) \cup (\{\Re z = z_{0}\}\setminus U(0,\delta))$.

    \item[\rm (2)]  $R(z)$ satisfies the jump condition
      \begin{equation} \label{tranRjump}
        R_{+}(z) = R_{-}(z)J_{R}(z), \quad J_{R}(z) =
        \left\{
          \begin{array}{cc}
            P(z)N^{-1}(z),  &  z\in \partial U(0,\delta),  \\
            N(z)J_{A}(z)N^{-1}(z),  &  z\in \Sigma_{R}\setminus\partial U(0,\delta).
          \end{array}
        \right.
      \end{equation}

    \item[\rm (3)]  As $z\to \infty$, we have
      \begin{equation}
        R(z) = I + \frac{R_{1}}{z} + O\left(\frac{1}{z^{2}}\right).
      \end{equation}

    \end{itemize}
\end{rhp}
From \eqref{Rephi}, we see that for $z\in \{\Re z = z_{0}\} \setminus U(0,\delta)$,
\begin{equation}
  J_{R}(z) = I + O(e^{-ct|z-z_{0}|^{\frac{3}{2}}/(1+|z|^{\frac{1}{2}})^{2}})
\end{equation}
with some $c>0$.
Combining this with \eqref{tranRjumpdecay}, we have
\begin{equation}
  J_{R}(z) = I + O\left(\frac{1}{t^{1/3}z}\right)
\end{equation}
uniformly for $z\in\Sigma_{R}$. Therefore, $R(z)$ satisfies a small-norm RH problem for $t$ sufficiently large.
Moreover, by standard theory of small-norm RH problems\cite{D, DZ}, we obtain from \eqref{tranRlocaljump} that
\begin{equation}\label{R112}
  \begin{aligned}
    (R_{1})_{12} &= \frac{1}{2\pi i}\int_{\partial U(0,\delta)}(J_{R})_{12}(w)\,dw + O(t^{-\frac{2}{3}}) \\
    &= -i\pi^{\frac{1}{3}}t^{-\frac{1}{3}}\left(\Phi^{(P_{34})}_{1}(s(x,t))\right)_{12} + O(t^{-\frac{2}{3}}),
  \end{aligned}
\end{equation}
as $t\to +\infty$ and  $x\to +\infty$ such that $t^{\frac{2}{3}}\left(\frac{\pi}{2}\frac{x}{\sqrt{t}}-1\right)$ is bounded.

\section{Large $t$ asymptotics of $\Psi(z)$ for $x^{2}t$ bounded}\label{sec:LargetBe}
In this section, we carry out asymptotic analysis of the RH problem for $\Psi(z)$ as $t\to +\infty$ and $x\to 0$ such that $x^{2}t$ is bounded. The first transformation $\Psi \to T$ is defined the same as \eqref{defT}. Since as $t\to +\infty$, $\sigma(tz,t)\to\chi_{(-\infty,1)}(z)$, we have
\begin{equation}
  J_{T}(z) = \left(
    \begin{array}{cc}
      e^{-i\pi \alpha} & 1-\sigma(tz,t) \\
      0  &  e^{i\pi \alpha}
    \end{array}
  \right) \to
  \left\{
    \begin{array}{cc}
      \left(
        \begin{array}{cc}
          e^{-i\pi\alpha}  &  0\\
          0  &  e^{i\pi\alpha}
        \end{array}
      \right),  &  z\in(0,1),  \\

      \left(
        \begin{array}{cc}
          e^{-i\pi\alpha}  &  1  \\
          0  &  e^{i\pi\alpha}
        \end{array}
      \right),  &  z\in(1,+\infty).
    \end{array}
  \right.
\end{equation}
We construct the global parametrix using the parametrix $\Phi^{(P_{3})}(z,s)$ defined in Appendix \ref{P3parametrix}.

For a sufficiently small constant $\delta>0$, we define
\begin{equation}\label{defsmallxR}
  R(z) = T(z)\left\{
  \begin{aligned}
    &\Phi^{(P_{3})}(z,x^{2}t)^{-1}, \qquad\qquad |z|>\delta\,\,\, \mbox{and}\,\,\, |z-1|>\delta,  \\
    &\left(E_{0}(z,x^{2}t)
      \left(
        \begin{array}{cc}
          1  &  \frac{e^{i\pi \alpha}}{2\pi i}\int_{0}^{1}\zeta_{+}^{\alpha}\frac{1-\sigma(t\zeta,t)}{\zeta-z}\,d\zeta  \\
          0  &  1
        \end{array}
      \right)z^{\frac{\alpha}{2}\sigma_{3}}
    \right)^{-1}, \quad |z|<\delta,  \\
    &\left(E_{1}(z,x^{2}t)
    \left(
      \begin{array}{cc}
        1  &  \frac{1}{2\pi i}\left(\int_{0}^{2}\frac{1-\sigma(t\zeta,t)}{\zeta-z}\,d\zeta -\ln(z-2) \right) \\
        0  &  1
      \end{array}
    \right) e^{\mp \frac{1}{2}i\pi\alpha\sigma_{3}}\right)^{-1},  \\
    &\qquad\qquad\qquad\qquad\qquad\qquad  |z-1|<\delta\,\,\, \mbox{and}\,\,\, \pm\Im z>0,
  \end{aligned}
  \right.
\end{equation}
where $\ln(z-2)$ takes the branch $\arg(z-2)\in(0,2\pi)$ and $E_{0}(z,s)$, $E_{1}(z,s)$ are defined in \eqref{E0} and \eqref{E1}, respectively.

Then, it follows from \eqref{largetTjump}, \eqref{largetTinfty}, \eqref{defsmallxR} and \eqref{P3jump}-\eqref{E1} that $R(z)$ satisfies the following RH problem.
\begin{rhp}\label{RHPsmallxR}
  The function $R(z)$ satisfies the following properties.
  \begin{itemize}
    \item[\rm (1)] $R(z)$ is analytic in $\mathbb{C}\setminus\Sigma_{R}$ with $\Sigma_{R} = \partial U(0,\delta) \cup \partial U(1,\delta) \cup (\delta,1-\delta) \cup(1+\delta,+\infty)$.

    \item[\rm (2)] $R(z)$ satisfies the jump condition
    \begin{equation}
        R_{+}(z) = R_{-}(z)J_{R}(z),
    \end{equation}
    where
    \begin{equation}\label{smallxRjump}
      J_{R}(z) =
      \left\{
        \begin{aligned}
          &E_{0}(z,x^{2}t)
          \left(
            \begin{array}{cc}
              1  &  \frac{e^{i\pi \alpha}}{2\pi i}\int_{0}^{1}\zeta_{+}^{\alpha}\frac{1-\sigma(t\zeta,t)}{\zeta-z}\,d\zeta  \\
              0  &  1
            \end{array}
          \right)E_{0}(z,x^{2}t)^{-1},
          \quad z\in \partial U(0,\delta),  \\
          &E_{1}(z,x^{2}t)
          \left(
            \begin{array}{cc}
              1  &  \frac{1}{2\pi i}\int_{0}^{2}\frac{\chi_{(0,1)}(\zeta)-\sigma(t\zeta,t)}{\zeta-z}\,d\zeta  \\
              0  &  1
            \end{array}
          \right)E_{1}(z,x^{2}t)^{-1},
          \quad z\in \partial U(1,\delta),   \\
          &\Phi^{(P_{3})}_{-}(z,x^{2}t)
          \left(
            \begin{array}{cc}
              1  &  e^{-i\pi \alpha}\left(\chi_{(0,1)}(z)-\sigma(tz,t)\right)  \\
              0  &  1
            \end{array}
          \right)\Phi^{(P_{3})}_{-}(z,x^{2}t)^{-1},  \\
          &\qquad\qquad\qquad\qquad\qquad\qquad  z\in (\delta,1-\delta)\cup(1+\delta,+\infty).
        \end{aligned}
      \right.
    \end{equation}

    \item[\rm (3)] As $z\to \infty$, we have
    \begin{equation}
      R(z) = I + O\left(\frac{1}{z}\right).
    \end{equation}

  \end{itemize}
\end{rhp}
From \eqref{defsigma}, we have for $z\in (0,+\infty)$
\begin{equation}
  |\chi_{(0,1)}(z)-\sigma(tz,t)| \leqslant e^{-t|z-1|}.
\end{equation}
Since $x^{2}t$ is bounded, from \eqref{P3infinity}-\eqref{E0}
we see that $E_{0}(z,x^{2}t)$, $E_{1}(z,x^{2}t)$, $\Phi^{(P_{3})}_{-}(z,x^{2}t)$ and their inverses are bounded on the corresponding contours in \eqref{smallxRjump}. Therefore, from \eqref{smallxRjump} we have
\begin{equation}
  J_{R}(z) = I + O(e^{-t|z-1|}),\quad z\in (\delta,1-\delta)\cup(1+\delta,+\infty)
\end{equation}
and
\begin{equation}
  J_{R}(z) = I + O\left(\frac{1}{t^{2}}\right),\quad z\in \partial U(0,\delta)\cup \partial U(1,\delta).
\end{equation}
The error terms are uniform on the corresponding contours.

Then, standard arguments (see \cite{D, DZ}) give the asymptotics  as $t\to +\infty$
\begin{equation}\label{smallxRdecay}
  R(z) = I + O\left(\frac{1}{t^{2}(1+|z|)}\right),
\end{equation}
where the error term is uniform for $z\in \mathbb{C}\setminus \Sigma_{R}$ and $x^{2}t\in[0,M]$ with any constant $M>0$.

\section{Proof of Theorems}\label{sec:pfthm}

\subsection{Proof of Theorem \ref{thm1}}\label{pfthm1}
To derive the large $x$ asymptotics of $\ln F_{\sigma}(x,t)$, we first compute the asymptotic expansion of $\partial _{t}\ln F_{\sigma}(x,t)$ using the differential identity \eqref{partialtlnF}. For $z>0$, $\sqrt{z}$ denotes $\sqrt{z}_{+}$ in this section.
\begin{pro}
  As $x\to +\infty$, we have
  \begin{equation}\label{dtlnFas}
    \partial _{t}\ln F_{\sigma}(x,t) = -\frac{x}{2\pi}\int_{0}^{+\infty}\sigma(z,t)\frac{dz}{\sqrt{z}} + \frac{1}{4\pi^{2}}\left(\int_{0}^{+\infty}\sigma(z,t)\frac{dz}{\sqrt{z}}\right)^{2} + \frac{\alpha}{2}\sigma(0,t) + O\left(\frac{e^{t}\ln x}{x}\right),
  \end{equation}
  where the error term is uniform for $t\leqslant M$ with any constant $M>0$.
\end{pro}
\begin{proof}
  Via a change of variables, the differential identity \eqref{partialtlnF} is equivalent to
  \begin{equation}\label{PtlnFre1}
    \partial _{t}\ln F_{\sigma}(x,t) = \frac{ie^{i\pi \alpha}}{2\pi}\int_{0}^{+\infty} (\Psi_{+}^{-1}(x^{2}z)\partial _{z}\Psi_{+}(x^{2}z))_{21} (1-\sigma(z,t))\sigma(z,t)\,dz.
  \end{equation}
  From the transformations \eqref{defM} and \eqref{defS}, we have for $z>0$,
  \begin{equation}
    \Psi_{+}(x^{2}z) = x^{-\frac{1}{2}\sigma_{3}}S_{+}(z)e^{-ix\sqrt{z}\sigma_{3}}
    \left(
      \begin{array}{cc}
        1 & 0 \\
        e^{-i\pi \alpha}\frac{1}{1-\sigma(z,t)} & 1
      \end{array}
    \right).
  \end{equation}
  Thus
  \begin{equation}\label{PsiinvdPsi}
    (\Psi_{+}^{-1}(x^{2}z)\partial _{z}\Psi_{+}(x^{2}z))_{21} = e^{-i\pi \alpha}\frac{\partial_{z}\sigma(z,t)}{(1-\sigma(z,t))^{2}} + e^{-i \pi \alpha}\frac{1}{1-\sigma(z,t)}\frac{ix}{\sqrt{z}} + \varphi (z,x,t),
  \end{equation}
  with
  \begin{equation}\label{defmathcalu}
    \varphi (z,x,t)= \left(
    \left(
      \begin{array}{cc}
        1 & 0 \\
        -\frac{e^{-i\pi\alpha}}{1-\sigma(z,t)} & 1
      \end{array}
    \right)e^{ix\sqrt{z}\sigma_{3}}S_{+}^{-1}(z)\partial_{z}S_{+}(z)e^{-ix\sqrt{z}\sigma_{3}}
    \left(
      \begin{array}{cc}
        1 & 0\\
        \frac{e^{-i\pi\alpha}}{1-\sigma(z,t)} & 1
      \end{array}
    \right)
    \right)_{21}.
  \end{equation}
  From \eqref{defsigma}, we have
  \begin{equation}\label{sigmaid}
    \frac{\partial_{z}\sigma(z,t)}{1-\sigma(z,t)} = -\sigma(z,t).
  \end{equation}
  Substituting \eqref{PsiinvdPsi} into \eqref{PtlnFre1} and using \eqref{sigmaid}, we obtain
  \begin{equation}
    \begin{aligned}\label{partialtlnFsp1}
      \partial _{t}\ln F_{\sigma}(x,t) =& -\frac{x}{2\pi}\int_{0}^{+\infty}\sigma(z,t)\frac{dz}{\sqrt{z}} - \frac{i}{2\pi}\int_{0}^{+\infty}\sigma^{2}(z,t)dz \\
      &+ \frac{ie^{i\pi \alpha}}{2\pi}\int_{0}^{+\infty} \varphi (z,x,t) (1-\sigma(z,t))\sigma(z,t)\,dz.
    \end{aligned}
  \end{equation}
  According to \eqref{defR1}, we split the last integral into two parts. Denote
  \begin{equation}\label{Ij}
    I_{j} = \frac{ie^{i\pi \alpha}}{2\pi}\int_{D_{j}} \varphi (z,x,t) (1-\sigma(z,t))\sigma(z,t)\,dz,\quad j=1,2,
  \end{equation}
  with
  \begin{equation}
    D_{1} = (0,\delta),\quad D_{2} = (\delta,+\infty).
  \end{equation}
  We first evaluate $I_{1}$. From \eqref{defP0}, \eqref{defR1} and \eqref{defmathcalu}, we have for $z\in(0,\delta)$
  \begin{equation}
    \begin{aligned}\label{localmathcalu}
      \varphi(z,x,t)(1-\sigma(z,t)) = &\left(\Phi^{(\Be)}_{+}(x^{2}z)^{-1}E^{-1}(z)R^{-1}(z)\partial_{z}R(z)E(z)\Phi^{(\Be)}_{+}(x^{2}z)\right)_{21}  \\
      &+ \left(\Phi^{(\Be)}_{+}(x^{2}z)^{-1}E^{-1}(z)\partial_{z}E(z)\Phi^{(\Be)}_{+}(x^{2}z)\right)_{21}  \\
      + 2\pi i&e^{-i\pi \alpha}x^{2}K_{\Be}(x^{2}z,x^{2}z) - e^{-i\pi\alpha}\frac{ix}{\sqrt{z}} + e^{-i\pi\alpha}\frac{\partial}{\partial z}\ln(1-\sigma(z,t)),
    \end{aligned}
  \end{equation}
  where
  \begin{equation}\label{KBezz}
    K_{\Be}(z,z) = \frac{1}{4}\left(J_{\alpha}^{2}(\sqrt{z})-J_{\alpha+1}(\sqrt{z})J_{\alpha-1}(\sqrt{z})\right).
  \end{equation}
  Denote $\varphi _{j}(j=1,2,3,4,5)$ the five terms on the right-hand side of \eqref{localmathcalu}.
  Since $E(z)$ and $R(z)$ are analytic in $U(0,\delta)$, we have from \eqref{deflargexE}, \eqref{R1decay}, \eqref{dR1decay} that
  \begin{equation}\label{u1split}
    \varphi_{1}(\frac{z}{x^{2}},x,t) = J_{\alpha}(\sqrt{z})^{2}O(1) + zJ_{\alpha}'(\sqrt{z})^{2}O\left(\frac{1}{x^{2}}\right) + \sqrt{z}J_{\alpha}(\sqrt{z})J_{\alpha}'(\sqrt{z})O\left(\frac{1}{x}\right),
  \end{equation}
  where the error terms are uniform for $z\in(0,x^{2}\delta)$. Using the asymptotic behaviors of $J_{\alpha}(z)$ and $J_{\alpha}'(z)$\cite[(10.7.3), (10.17.3), (10.17.9)]{O}, we have that as $z\to 0$,
  \begin{equation}\label{Bessel0as}
    J_{\alpha}(\sqrt{z})^{2}\sim z^{\alpha},\quad zJ_{\alpha}'(\sqrt{z})^{2}\sim z^{\alpha}, \quad \sqrt{z}J_{\alpha}(\sqrt{z})J_{\alpha}'(\sqrt{z})\sim z^{\alpha},
  \end{equation}
  while as $z\to +\infty$,
  \begin{equation}\label{Besselinfas}
    \begin{aligned}
      J_{\alpha}(\sqrt{z})^{2} = \frac{2}{\pi}\frac{1}{\sqrt{z}}\cos^{2}&(\sqrt{z}-\frac{1}{2}\alpha\pi-\frac{\pi}{4}) + \frac{4\alpha^{2}-1}{8\pi z}\cos(2\sqrt{z}-\alpha\pi) + O\left(\frac{1}{z^{3/2}}\right),  \\
      zJ_{\alpha}'(\sqrt{z})&^{2} = \frac{2}{\pi}\sqrt{z}\sin^{2}(\sqrt{z}-\frac{1}{2}\alpha\pi-\frac{\pi}{4}) + O(1),  \\
      \sqrt{z}J_{\alpha}(\sqrt{z})J_{\alpha}'&(\sqrt{z}) = -\frac{1}{\pi}\sin(2\sqrt{z}-\alpha\pi-\frac{\pi}{2}) + O\left(\frac{1}{\sqrt{z}}\right),  \\
      K_{\Be}(z,z) &= \frac{1}{2\pi \sqrt{z}} - \frac{1}{4\pi z}\cos(2\sqrt{z}-\alpha \pi) + O\left(\frac{1}{z^{3/2}}\right).
    \end{aligned}
  \end{equation}
  Hence, there exist some $M_{1},M_{2}>0$ such that
  \begin{equation}
    \int_{0}^{x^{2}\delta}\bigg|J_{\alpha}(\sqrt{z})^{2}\bigg|\,dz\leqslant M_{1}\int_{0}^{x^{2}\delta}(1+z)^{-\frac{1}{2}}\left(\frac{z}{1+z}\right)^{\alpha}\,dz \leqslant M_{2}x.
  \end{equation}
  Similarly, we have
  \begin{equation}
    \int_{0}^{x^{2}\delta}\bigg|zJ_{\alpha}'(\sqrt{z})^{2}\bigg|\,dz\leqslant M_{2}x^{3},\quad \int_{0}^{x^{2}\delta}\bigg|\sqrt{z}J_{\alpha}(\sqrt{z})J_{\alpha}'(\sqrt{z})\bigg|\,dz\leqslant M_{2}x^{2}.
  \end{equation}
  Therefore, we obtain
  \begin{equation}\label{u1}
    \frac{ie^{i\pi \alpha}}{2\pi}\int_{0}^{\delta} \varphi _{1}(z,x,t) \sigma(z,t)\,dz = \frac{ie^{i\pi \alpha}}{2\pi}\int_{0}^{x^{2}\delta} \varphi _{1}(\frac{z}{x^{2}},x,t)\sigma(\frac{z}{x^{2}},t)\frac{dz}{x^{2}} = O\left(\frac{e^{t}}{x}\right),
  \end{equation}
  where the error term is uniform for $t\leqslant M$.

  From \eqref{deflargexE} and \eqref{Besselmodel}, we have
  \begin{equation}
    \begin{aligned}\label{mathcalu2}
      \varphi_{2}(z,x,t) =& i\pi e^{-i\pi\alpha}x^{2}zJ_{\alpha}'(x\sqrt{z})^{2}\left(\frac{iF'(z)+\frac{i}{8z}(e^{-2F(z)}-e^{2F(z)})}{x\sqrt{z}}\right)  \\
      &- i\pi e^{-i\pi\alpha}J_{\alpha}(x\sqrt{z})^{2}\left(x\sqrt{z}\left(-iF'(z)+\frac{i}{8z}(e^{-2F(z)}-e^{2F(z)})\right)+O\left(1\right)\right)  \\
      &+ 2i\pi e^{-i\pi\alpha}x\sqrt{z}J_{\alpha}(x\sqrt{z})J_{\alpha}'(x\sqrt{z})\left(\frac{1}{8z}(e^{2F(z)}+e^{-2F(z)}-2)+O\left(\frac{1}{x}\right)\right),
    \end{aligned}
  \end{equation}
  where $F(z)$ is defined in \eqref{defF} and is independent of $x$.
  The terms in the parentheses after the Bessel functions in \eqref{mathcalu2} are analytic in $U(0,\delta)$ due to the analyticity of $E(z)$.
  From \eqref{Bessel0as} and \eqref{Besselinfas}, we have for some $M_{1}>0$,
  \begin{equation}
    \begin{aligned}
      \bigg| J_{\alpha}(\sqrt{z})^{2} - \frac{2}{\pi\sqrt{z}}\cos^{2}(\sqrt{z}-\frac{1}{2}\alpha\pi-\frac{\pi}{4}) -& \frac{4\alpha^{2}-1}{8\pi (1+z)}\cos(2\sqrt{z}-\alpha\pi) \bigg|     \\
      \leqslant& M_{1}\left(\frac{1}{1+z}\right)^{\frac{3}{2}}\left(\frac{z}{1+z}\right)^{\alpha_{1}},\quad \\
      \bigg| zJ_{\alpha}'(\sqrt{z})^{2} - \frac{2}{\pi}\sqrt{z}\sin^{2}(\sqrt{z}-\frac{1}{2}\alpha\pi-&\frac{\pi}{4}) \bigg| \leqslant M_{1}\left(\frac{z}{1+z}\right)^{\alpha_{2}},   \\
      \bigg| \sqrt{z}J_{\alpha}(\sqrt{z})J_{\alpha}'(\sqrt{z}) - \frac{1}{\pi}\cos(2\sqrt{z}-\alpha\pi) &\bigg| \leqslant M_{1}\left(\frac{1}{1+z}\right)^{\frac{1}{2}}\left(\frac{z}{1+z}\right)^{\alpha_{3}},
    \end{aligned}
  \end{equation}
  where $\alpha_{1}=\min(\alpha,-\frac{1}{2})$, $\alpha_{2}=\min(\alpha,\frac{1}{2})$, $\alpha_{3}=\min(\alpha,0)$.
  Thus
  \begin{equation}\label{u21}
    \begin{aligned}
      \frac{ie^{i\pi \alpha}}{2\pi}&\int_{0}^{\delta} \varphi _{2}(z,x,t) \sigma(z,t)\,dz     \\
      &= -\frac{1}{\pi}\int_{0}^{\delta}x\sqrt{z}\sin^{2}(x\sqrt{z}-\frac{1}{2}\alpha\pi-\frac{\pi}{4})\left(\frac{iF'(z)+\frac{i}{8z}(e^{-2F(z)}-e^{2F(z)})}{x\sqrt{z}}\right)\sigma(z,t)\,dz     \\
      &+ \frac{1}{\pi}\int_{0}^{\delta}\frac{1}{x\sqrt{z}}\cos^{2}(x\sqrt{z}-\frac{1}{2}\alpha\pi-\frac{\pi}{4})x\sqrt{z}\left(-iF'(z)+\frac{i}{8z}(e^{-2F(z)}-e^{2F(z)})\right)\sigma(z,t)\,dz     \\
      &+ \int_{0}^{\delta}\frac{4\alpha^{2}-1}{16\pi(1+x^{2}z)}\cos(2x\sqrt{z}-\alpha\pi)x\sqrt{z}\left(-iF'(z)+\frac{i}{8z}(e^{-2F(z)}-e^{2F(z)})\right)\sigma(z,t)\,dz    \\
      &- \frac{1}{\pi}\int_{0}^{\delta}\cos(2x\sqrt{z}-\alpha\pi)\frac{1}{8z}(e^{2F(z)}+e^{-2F(z)}-2)\sigma(z,t)\,dz + O\left(\frac{e^{t}}{x}\right).
    \end{aligned}
  \end{equation}
  Denote $\tilde{I}_{j}(j=1,2,3,4)$ the four integrals on the right-hand side of the above equation.
  Note that $(e^{-2F(z)}-e^{2F(z)})/\sqrt{z}$ is analytic at $z=0$, by using Riemann-Lebesgue lemma we derive
  \begin{equation}
    \begin{aligned}
      \tilde{I}_{1}+\tilde{I}_{2} &= -\frac{i}{\pi}\int_{0}^{\delta}F'(z)\sigma(z,t)\,dz + \frac{i}{8\pi}\int_{0}^{\delta}\frac{\sin(2x\sqrt{z}-\alpha\pi)}{\sqrt{z}}\frac{e^{-2F(z)}-e^{2F(z)}}{\sqrt{z}}\sigma(z,t)\,dz   \\
      &= -\frac{i}{\pi}\int_{0}^{\delta}F'(z)\sigma(z,t)\,dz + O\left(\frac{e^{t}}{x}\right).
    \end{aligned}
  \end{equation}
  From Proposition \ref{proF} we have for $z\in(0,\delta)$,
  \begin{equation}
    \sqrt{z}\left(-iF'(z)+\frac{i}{8z}(e^{-2F(z)}-e^{2F(z)})\right)\sigma(z,t) = -ic_{1}(t)\sigma(0,t) + O(e^{t}z)
  \end{equation}
  with $c_{1}(t)$ defined in \eqref{defc1t}.
  Thus
  \begin{equation}
    \begin{aligned}
      \tilde{I}_{3} &= \int_{0}^{\delta}\frac{4\alpha^{2}-1}{16\pi(1+x^{2}z)}\cos(2x\sqrt{z}-\alpha\pi)xc_{1}(t)\sigma(0,t)\,dz + O\left(\frac{e^{t}}{x}\right)     \\
      &= \frac{4\alpha^{2}-1}{16\pi}c_{1}(t)\sigma(0,t)\int_{0}^{x\sqrt{\delta}}\frac{2z}{1+z^{2}}\cos(2z-\alpha\pi)\frac{dz}{x} + O\left(\frac{e^{t}}{x}\right)\\
      &=O\left(\frac{e^{t}}{x}\right).
    \end{aligned}
  \end{equation}
  Similarly,
  \begin{equation}
    \tilde{I}_{4} = -\frac{1}{\pi}\int_{0}^{x\sqrt{\delta}}2z \cos(2z-\alpha\pi)\frac{1}{2}c_{1}^{2}(t)\sigma(0,t)\frac{dz}{x^{2}} + O\left(\frac{e^{t}}{x}\right) = O\left(\frac{e^{t}}{x}\right).
  \end{equation}
  Hence we have
  \begin{equation}\label{u23}
    \frac{ie^{i\pi \alpha}}{2\pi}\int_{0}^{\delta} \varphi _{2}(z,x,t) \sigma(z,t)\,dz = -\frac{i}{\pi}\int_{0}^{\delta}F'(z)\sigma(z,t)\,dz + O\left(\frac{e^{t}}{x}\right).
  \end{equation}

  \noindent Next we estimate the integral of $\varphi _{3}$ and $\varphi _{4}$. Since $\sigma(z,t) = \sigma(0,t) + O(e^{t}z)$ for $z\in(0,\delta)$, we have from \eqref{KBezz} and \eqref{Besselinfas} that
  \begin{equation}\label{u341}
    \frac{ie^{i\pi \alpha}}{2\pi}\int_{0}^{\delta} (\varphi _{3} + \varphi _{4})(z,x,t) \sigma(z,t)\,dz = -\int_{0}^{x^{2}\delta}(K_{\Be}(z,z)-\frac{1}{2\pi\sqrt{z}}) \sigma(0,t)\,dz + O\left(\frac{e^{t}}{x}\right).
  \end{equation}
  From \cite[(1.16)]{C}, we see that as $s\to +\infty$,
  \begin{equation}
    -\int_{0}^{s}K_{\Be}(z,z)dz = -\frac{\sqrt{s}}{\pi} + \frac{\alpha}{2} + O\left(\frac{\ln s}{\sqrt{s}}\right).
  \end{equation}
  Thus
  \begin{equation}\label{u3u4}
    \frac{ie^{i\pi \alpha}}{2\pi}\int_{0}^{\delta} (\varphi _{3} + \varphi _{4})(z,x,t)\sigma(z,t)\,dz = \frac{\alpha}{2}\sigma(0,t) + O\left(\frac{e^{t}\ln x}{x}\right).
  \end{equation}
  For $\varphi_{5}(z,x,t)$, direct computation gives
  \begin{equation}\label{u5}
    \frac{ie^{i\pi \alpha}}{2\pi}\int_{0}^{\delta} \varphi _{5}(z,x,t) \sigma(z,t)\,dz = \frac{i}{\pi}\int_{0}^{\delta}(F'(z)-d_{+}'(z))\sigma(z,t)\,dz.
  \end{equation}
  Combining \eqref{Ij}, \eqref{localmathcalu}, \eqref{u1}, \eqref{u23}, \eqref{u3u4} and \eqref{u5}, we obtain
  \begin{equation}\label{I1asymptotic}
    I_{1} = \frac{\alpha}{2}\sigma(0,t) -\frac{i}{\pi}\int_{0}^{\delta}d_{+}'(z)\sigma(z,t)\,dz + O\left(\frac{e^{t}\ln x}{x}\right),
  \end{equation}
 where the error term is uniform for $t\leqslant M$.

  Next, we evaluate $I_{2}$. From \eqref{defmathcalu}, \eqref{defR1}, \eqref{defN}, \eqref{R1decay} and \eqref{dR1decay}, we have
  \begin{equation}
    I_{2} = -\frac{i}{\pi}\int_{\delta}^{+\infty}d_{+}'(z)\sigma(z,t)\,dz + \frac{1}{8\pi}\int_{\delta}^{+\infty}\frac{1}{z}\cos\left(2x\sqrt{z}+2iF(z)-\pi\alpha\right)\sigma(z,t)dz + O\left(\frac{e^{t}}{x}\right).
  \end{equation}
  From \eqref{defF} and \eqref{defd}, we see that
  \begin{equation}
    F(z) = O\left(\frac{1}{\sqrt{z}}\right)
  \end{equation}
  uniformly for $z\in(\delta,+\infty)$. Hence, using Riemann-Lebesgue lemma, we have
  \begin{equation}
    \frac{1}{8\pi}\int_{\delta}^{+\infty}\frac{1}{z}\cos\left(2x\sqrt{z}+2iF(z)-\pi\alpha\right)\sigma(z,t)dz = O\left(\frac{e^{t}}{x}\right),\quad x\to +\infty.
  \end{equation}
  Therefore, we obtain
  \begin{equation}\label{I2asymp}
    I_{2} =  -\frac{i}{\pi}\int_{\delta}^{+\infty}d_{+}'(z)\sigma(z,t)\,dz + O\left(\frac{e^{t}}{x}\right),\quad x\to +\infty.
  \end{equation}
  Combining \eqref{partialtlnFsp1}, \eqref{Ij}, \eqref{I1asymptotic}, \eqref{I2asymp}, we arrive at
  \begin{equation}\label{dtlnFas1}
    \begin{aligned}
      \partial _{t}\ln F_{\sigma}(x,t) =& -\frac{x}{2\pi}\int_{0}^{+\infty}\sigma(z,t)\frac{dz}{\sqrt{z}} - \frac{i}{2\pi}\int_{0}^{+\infty}\sigma^{2}(z,t)dz   \\
      &- \frac{i}{\pi}\int_{0}^{+\infty}d_{+}'(z)\sigma(z,t)\,dz + \frac{\alpha}{2}\sigma(0,t) + O\left(\frac{e^{t}\ln x}{x}\right),
    \end{aligned}
  \end{equation}
  where the error term is uniform for $t\leqslant M$.
  It remains to proof the following identity:
  \begin{equation}
    - \frac{i}{2\pi}\int_{0}^{+\infty}\sigma^{2}(z,t)dz- \frac{i}{\pi}\int_{0}^{+\infty}d_{+}'(z)\sigma(z,t)\,dz = \frac{1}{4\pi^{2}}\left(\int_{0}^{+\infty}\sigma(z,t)\frac{dz}{\sqrt{z}}\right).
  \end{equation}
  For any fixed $z_{1}\in(0,+\infty)$, replacing the integration path in \eqref{defd} by $\Sigma_{r}(z_{1}) = (0,z_{1}-r]\cup\{z_{1}+re^{i\theta}|\theta\in(-\pi,0)\}\cup[z_{1}+r,+\infty)$ with $r>0$ sufficiently small and using integration by parts, we have
  \begin{equation}
    \begin{aligned}
      d_{+}'(z_{1}) =& -\frac{d}{dz}\left(\frac{1}{2\pi i}\int_{\Sigma_{r}(z_{1})}\ln (1-\sigma(\zeta,t))\frac{\sqrt{z}\,d\zeta}{\sqrt{\zeta}(\zeta-z)}\right)\Bigg| _{z=z_{1}}   \\
      =& -\frac{1}{2\pi i}\int_{\Sigma_{r}(z_{1})}\ln (1-\sigma(\zeta,t))\frac{(\zeta+z_{1})}{2\sqrt{\zeta}\sqrt{z_{1}}}\,d\zeta  \\
      =& -\frac{1}{2\pi i}\int_{\Sigma_{r}(z_{1})}\frac{\partial_{\zeta}\sigma(\zeta,t)}{1-\sigma(\zeta,t)}\frac{\sqrt{\zeta}\,d\zeta}{\sqrt{z_{1}}(z_{1}-\zeta)}.
    \end{aligned}
  \end{equation}
  Using \eqref{sigmaid} we obtain
  \begin{equation}
    d_{+}'(z) = \left(\frac{1}{2\pi i}\int_{0}^{+\infty}\sigma(\zeta,t)\frac{\sqrt{\zeta}\,d\zeta}{\sqrt{z}(z-\zeta)}\right)_{+}.
  \end{equation}
  Therefore, by the Sokhotski-Plemelj formula, we have
  \begin{equation}\label{intcal1}
    \begin{aligned}
      -\frac{i}{2\pi}\int_{0}^{+\infty}\sigma^{2}(z,t)dz -& \frac{i}{\pi}\int_{0}^{+\infty}d_{+}'(z)\sigma(z,t)\,dz  \\
      &= \frac{1}{2\pi^{2}}\int _{0}^{+\infty} \left(P.V.\int _{0}^{+\infty}\sigma(\zeta,t)\frac{\zeta}{\zeta-z}\frac{d\zeta}{\sqrt{z}\sqrt{\zeta}}\right)\sigma(z,t)\,dz  \\
      &= \frac{1}{2\pi^{2}}\int _{0}^{+\infty} \left(P.V.\int _{0}^{+\infty}\sigma(\zeta,t)\frac{-z}{\zeta-z}\frac{d\zeta}{\sqrt{z}\sqrt{\zeta}}\right)\sigma(z,t)\,dz  \\
      &= \frac{1}{4\pi^{2}}\left(\int_{0}^{+\infty}\sigma(z,t)\frac{dz}{\sqrt{z}}\right)^{2}.
    \end{aligned}
  \end{equation}
  At the second equality, we interchange the order of integration and then swap the variable names. Substituting \eqref{intcal1} into \eqref{dtlnFas1}, we obtain \eqref{dtlnFas}.
\end{proof}

Using integration by parts, we have
\begin{equation}
  -\frac{x}{2\pi}\int_{0}^{+\infty}\sigma(z,t)\frac{dz}{\sqrt{z}} = \frac{x}{\pi}\int_{0}^{+\infty}\sqrt{z}\frac{\partial}{\partial z}\sigma(z,t)\,dz = -\frac{x}{\pi}\int_{0}^{+\infty}\sqrt{z}\frac{\partial}{\partial t}\sigma(z,t)\,dz.
\end{equation}
Integrating \eqref{dtlnFas} with respect to $t$ from $-\infty$ to $t$, we derive
\begin{equation}\label{lnFaslnx}
  \ln F_{\sigma}(x,t) = -\frac{x}{\pi}\int_{0}^{+\infty}\sqrt{z}\sigma(z,t)\,dz + c_{0}(t) + \frac{\alpha}{2}\ln(1+e^{t}) + O\left(\frac{\ln x}{x}\right).
\end{equation}
To improve the error term in \eqref{lnFaslnx}, we compute the large $x$ asymptotics of $\partial_{x}\ln F_{\sigma}(x,t)$.
From the identity \eqref{partialxlnF} and the transformations \eqref{defM}, \eqref{defS} and \eqref{defR1}, we have
\begin{equation}
  \partial_{x}\ln F_{\sigma}(x,t) = (N_{1})_{12} + (R_{1})_{12} - \frac{4\alpha^{2}-1}{8x}.
\end{equation}
Then it follows from \eqref{N112}, \eqref{largexR112} and \eqref{sigmaid} that
\begin{equation}\label{FTpxlnF}
  \begin{aligned}
    \partial_{x}\ln F_{\sigma}(x,t) &= \frac{1}{2\pi}\int_{0}^{+\infty}\frac{\ln(1-\sigma(\zeta,t))}{\sqrt{\zeta}}\,d\zeta + O\left(\frac{1}{x^{2}}\right)  \\
    &= \frac{1}{\pi}\int_{0}^{+\infty}\sqrt{\zeta}\frac{\sigma'(\zeta,t)}{1-\sigma(\zeta,t)}\,d\zeta + O\left(\frac{1}{x^{2}}\right)  \\
    &= -\frac{1}{\pi}\int_{0}^{+\infty}\sqrt{z}\sigma(z,t)\,dz + O\left(\frac{1}{x^{2}}\right).
  \end{aligned}
\end{equation}
The error term is uniform for $t\leqslant M$. Therefore, we have
\begin{equation}\label{lxpxlnF}
  \int_{+\infty}^{x}\left(\partial_{X}\ln F_{\sigma}(X,t)+\frac{1}{\pi}\int_{0}^{+\infty}\sqrt{z}\sigma(z,t)\,dz\right)\,dX = O\left(\frac{1}{x}\right).
\end{equation}
The asymptotics \eqref{lnFaslnx} implies that
\begin{equation}
  \left(\ln F_{\sigma}(X,t)+\frac{X}{\pi}\int_{0}^{+\infty}\sqrt{z}\sigma(z,t)\right)\bigg|_{X=+\infty} = c_{0}(t) + \frac{\alpha}{2}\ln(1+e^{t}).
\end{equation}
Thus, from \eqref{lxpxlnF} we obtain \eqref{thm1lxlnF} and complete the proof of Theorem \ref{thm1}.

\subsection{Proof of Theorem \ref{thm3}}
\subsubsection*{Proof of \eqref{largexu}}
Let $M'$ be a large enough constant.  For $t\leqslant M'$, \eqref{largexu} follows immediately from \eqref{defu} and \eqref{FTpxlnF}.
For $M'\leqslant t\leqslant cx^{2}$ with any constant $c\in(0,\frac{\pi^{2}}{4})$, we have from \eqref{uid}, \eqref{defM}, \eqref{defS}, \eqref{defN} and \eqref{defRhat} that
\begin{equation}
  u_{\sigma}(x,t) = -(N_{1})_{12} - (\hat{R}_{1})_{12} - \frac{1}{2}xt.
\end{equation}
Then, substituting \eqref{N112} into the above equation and using \eqref{Rhatdecay}, we obtain \eqref{largexu}, and the error term is
uniform for $t\leqslant cx^{2}$.

\subsubsection*{Proof of \eqref{largetu}}
For $\frac{\pi}{2}\frac{x}{\sqrt{t}}$ on any compact subinterval of $(0,1)$,
we have from the identity \eqref{uid} and the transformations \eqref{defT}, \eqref{deflargetS}, \eqref{defA}, \eqref{defB} and \eqref{deflargetR} that
\begin{equation}\label{largetlnFxid}
  u_{\sigma}(x,t) = -\frac{1}{2}xt -\sqrt{t}\sqrt{z_{0}}\left((R_{1})_{12}+(P^{(\infty)}_{1})_{12}\right) - i\sqrt{t}g_{1}(x,t) .
\end{equation}
Substituting \eqref{Pinfty112}, \eqref{g1larget} and \eqref{largetRdecay} into \eqref{largetlnFxid} and using \eqref{z0}, we obtain
\begin{equation}
  \begin{aligned}
    u_{\sigma}(x,t) &= -\frac{1}{2}xt -\alpha \sqrt{t}\sqrt{z_{0}} - i\sqrt{t}\left(\frac{1}{2}ix\sqrt{t}z_{0}+\frac{2it}{3\pi}(1-z_{0})^{\frac{3}{2}}+O\left(\frac{1}{t}\right)\right)+O\left(\frac{1}{\sqrt{t}}\right)    \\
    &= - \frac{\pi^{2}}{24}x^{3} - \alpha \sqrt{t}\left(1-\frac{\pi^{2}}{4}\frac{x^{2}}{t}\right)^{\frac{1}{2}} + O\left(\frac{1}{\sqrt{t}}\right),\quad t\to +\infty.
  \end{aligned}
\end{equation}
The error term is uniform for $\frac{\pi}{2}\frac{x}{\sqrt{t}}$ on any compact subinterval of $(0,1)$.

\subsubsection*{Proof of \eqref{tranu}}
In the transition regime, we have from \eqref{uid}, \eqref{defT}, \eqref{deflargetS}, \eqref{defA}, \eqref{tranglobal} and \eqref{deftranR} that
\begin{equation}\label{tranlnFxid}
  u_{\sigma}(x,t) = -\frac{1}{2}xt - \sqrt{t}(R_{1})_{12} - i\sqrt{t}g_{1}(x,t) .
\end{equation}
It follows from \eqref{g1larget} that as $t\to +\infty$,
\begin{equation}
  g_{1}(x,t) = \frac{2it}{3\pi} + i\frac{t}{\pi}\left(\frac{\pi}{2}\frac{x}{\sqrt{t}}-1\right)z_{0} + \frac{it}{4\pi}z_{0}^{2} + O(tz_{0}^{3}) + O\left(\frac{1}{t}\right).
\end{equation}
Combining with \eqref{z0}, we obtain
\begin{equation}\label{g1tran}
  g_{1}(x,t) = \frac{2it}{3\pi} - \frac{i}{4}\left(\frac{t}{\pi}\right)^{-\frac{1}{3}}s^{2}  + O(tz_{0}^{3}) + O\left(\frac{1}{t}\right)
\end{equation}
with $s=-2\left(\frac{t}{\pi}\right)^{\frac{2}{3}}\left(\frac{\pi}{2}\frac{x}{\sqrt{t}}-1\right)$ bounded.
Substituting \eqref{g1tran}, \eqref{R112} into \eqref{tranlnFxid} and using \eqref{sxtasymp} and \eqref{P34cha},
we obtain \eqref{tranu}.

\subsubsection*{Proof of \eqref{smallxu}}
From \eqref{defT} and \eqref{defsmallxR}, we have
\begin{equation}
  t^{\frac{1}{4}\sigma_{3}}x^{\frac{1}{2}\sigma_{3}}\Psi(x^{2}tz) = R(z)\Phi^{(P_{3})}(z,tx^{2}),\quad |z|>1+\delta.
\end{equation}
Therefore, from \eqref{smallxRdecay} and \eqref{P3infinity}, we have as $t\to +\infty$,
\begin{equation}\label{psi112P3}
  (\Psi_{1})_{12} = x\sqrt{t}(\Phi^{(P_{3})}_{1}(x^{2}t))_{12} + O\left(\frac{x}{t^{3/2}}\right),
\end{equation}
where the error term is uniform for $x^2t$ bounded.
Substituting it into \eqref{uid} and combining with \eqref{P3RHcha}, we obtain \eqref{smallxu} and complete the proof of Theorem \ref{thm3}.

\subsection{Proof of Theorem \ref{thm2}}
From \eqref{partialxlnF}, \eqref{psi112P3} and \eqref{P3RHcha}, we have  as $t\to +\infty$
\begin{equation}\label{xlnFsmallx}
  \partial _{x}\ln F_{\sigma}(x,t) = -\frac{2}{x}\sigma_{III}(x^{2}t) + O\left(\frac{1}{t^{3/2}}\right),
\end{equation}
where the error term is uniform for $x^2t$ bounded.
It is seen from \eqref{P3boundary2} that the function $\tau\mapsto \frac{\sigma_{III}(\tau)}{\tau} $ is integrable on $[0,x^{2}t]$. Integrating both sides of \eqref{xlnFsmallx} with respect to $x$ and using $F_{\sigma}(0,t)=1$, we arrive at \eqref{lnFassmallx}. The equation \eqref{lnFassmallxKBe} follows directly from \eqref{lnFassmallx} and the integral representation of Bessel kernel determinant in \eqref{Beint}.

\section*{Acknowledgements}

We thank the anonymous referees for their  constructive suggestions. We also thank Pierre Le Doussal and  Gr\'egory Schehr for their helpful discussions. The work of Shuai-Xia Xu was supported in part by National Natural Science Foundation of China under grant numbers 12431008, 12371257  and 11971492 and Guangdong Basic and Applied Basic Research Foundation (Grant No.~2022B1515020063).
Yu-Qiu Zhao was supported in part by National Natural Science Foundation of China under grant numbers 11971489 and 12371077.

\begin{appendices}

\section{Local parametrix models}

\subsection{Bessel parametrix}
Define
\begin{equation}\label{Besselmodel}
  \Phi^{(\Be)}(z)=\frac{\sqrt{\pi}}{2}
  \left(
    \begin{array}{cc}
      1 & 0 \\
      \frac{4\alpha^{2}+3}{8}  &  1
    \end{array}
  \right)
  \left(
    \begin{array}{cc}
      2J_{\alpha}(\sqrt{z}) & -iH_{\alpha}^{(1)}(\sqrt{z})  \\
      2\sqrt{z}J_{\alpha}'(\sqrt{z})  &  -i\sqrt{z}(H_{\alpha}^{(1)})'(\sqrt{z})
    \end{array}
  \right)e^{-\frac{2\alpha+1}{4}\pi i \sigma_{3}},
\end{equation}
where $\arg z\in(0,2\pi)$.
Then $\Phi^{(\Be)}(z)$ solves the following RH problem (cf. \cite{KMVV, R}).
\begin{rhp} \label{RHPBessel}
  The function $\Phi^{(\Be)}(z)$ satisfies the following properties.
  \begin{itemize}
    \item[\rm (1)]  $\Phi^{(\Be)}(z)$ is analytic in $\mathbb{C}\setminus [0,+\infty)$.

    \item[\rm (2)]  $\Phi^{(\Be)}(z)$ satisfies the jump condition
      \begin{equation} \label{Besseljump}
        \Phi^{(\Be)}_{+}(z)=\Phi^{(\Be)}_{-}(z)
        \left(
          \begin{array}{cc}
            e^{-i\pi\alpha} & 1 \\
            0  & e^{i\pi\alpha}
          \end{array}
        \right),
        \quad z\in (0,+\infty).
        \end{equation}

    \item[\rm (3)]  As $z\to \infty$, we have
      \begin{equation}\label{Besselinfty}
        \begin{aligned}
          \Phi^{(\Be)}(z) =& \left(I + \frac{\Phi^{(\Be)}_{1}}{z} + O\left(\frac{1}{z^{2}}\right)\right)z^{-\frac{1}{4}\sigma_{3}}Ge^{-i\sqrt{z}\sigma_{3}}  \\
          &\qquad\qquad \times \left\{
            \begin{array}{ll}
              \left(
                \begin{array}{cc}
                  1 & 0\\
                  e^{-i\pi\alpha} & 1
                \end{array}
              \right), & 0<\arg z<\frac{\pi}{2}, \\

              I, & \frac{\pi}{2} <\arg z<\frac{3}{2}\pi, \\

              \left(
                \begin{array}{cc}
                  1 & 0\\
                  -e^{i\pi\alpha} & 1
                \end{array}
              \right), & \frac{3}{2}\pi<\arg z<2\pi,
            \end{array}
            \right.
        \end{aligned}
      \end{equation}
      with the branches chosen such that $\arg z\in (0,2\pi)$. $G$ is defined in \eqref{defG}, and
      \begin{equation}
        (\Phi^{(\Be)}_{1})_{12} = \frac{4\alpha^{2}-1}{8}.
      \end{equation}

    \item[\rm (4)] As $z\to 0$, we have
      \begin{equation}
        \Phi^{(\Be)}(z) = \left(
          \begin{array}{cc}
            1  &  0\\
            \frac{4\alpha^{2}+3}{8}+\alpha  &  1
          \end{array}
        \right)\left(
          \begin{array}{cc}
            O(z^{\frac{\alpha}{2}}) & O(z^{-|\frac{\alpha}{2}|}\ln |z|) \\
            O(z^{\frac{\alpha}{2}+1}) & O(z^{-\frac{\alpha}{2}})
          \end{array}
        \right).
      \end{equation}

  \end{itemize}
\end{rhp}

\subsection{Airy parametrix}

Let $\omega = e^{\frac{2}{3}\pi i}$, we define
\begin{equation}\label{Airymodel}
  \Phi^{(\Ai)}(z)=
    \left\{
      \begin{array}{ll}
        \sqrt{2\pi}
        \left(
          \begin{array}{cc}
            \Ai(z)  &  -\omega^{2}\Ai(\omega^{2}z)  \\
            -i\Ai'(z)  &  i\omega \Ai'(\omega^{2}z)
          \end{array}
        \right),  &  0 < \arg z < \frac{1}{2}\pi,  \\

        \sqrt{2\pi}
        \left(
          \begin{array}{cc}
            -\omega \Ai(\omega z)  &  -\omega^{2}\Ai(\omega^{2}z)\\
            i\omega^{2}\Ai'(\omega z)  &  i\omega \Ai'(\omega^{2}z)
          \end{array}
        \right),  &  \frac{1}{2}\pi < \arg z < \pi,  \\

        \sqrt{2\pi}
        \left(
          \begin{array}{cc}
            -\omega^{2}\Ai(\omega^{2}z)  &  \omega \Ai(\omega z)  \\
            i\omega \Ai'(\omega^{2}z)  &  -i\omega^{2}\Ai'(\omega z)
          \end{array}
        \right),  &   -\pi < \arg z < -\frac{1}{2}\pi,  \\

        \sqrt{2\pi}
        \left(
          \begin{array}{cc}
            \Ai(z)  &  \omega \Ai(\omega z)  \\
            -i\Ai'(z)  &  -i\omega^{2}\Ai'(\omega z)
          \end{array}
        \right),  &  -\frac{1}{2}\pi < \arg z <0.
      \end{array}
    \right.
\end{equation}
\begin{figure}[h]
  \centering
  \includegraphics[width=0.4\textwidth]{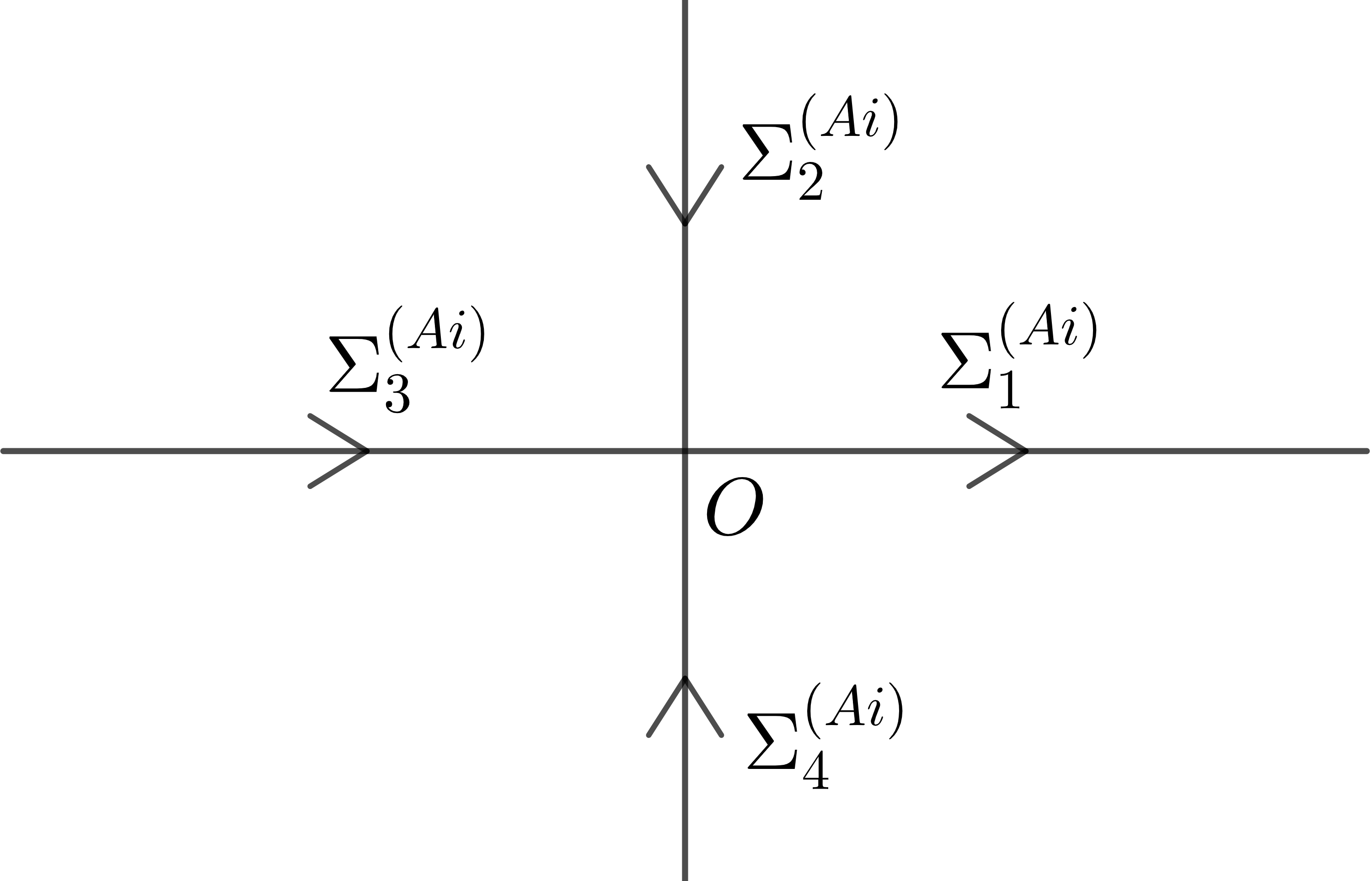}
  \caption{Jump contours and regions for $\Phi^{(\Ai)}$ \label{Airycontour}}
\end{figure}
Then $\Phi^{(\Ai)}(z)$ solves the following RH problem (cf. \cite{D}).
\begin{rhp} \label{RHPAiry}
  The function $\Phi^{(\Ai)}(z)$ satisfies the following properties.
  \begin{itemize}
    \item[\rm (1)]  $\Phi^{(\Ai)}(z)$ is analytic in $\mathbb{C}\setminus \bigcup_{k=1}^{4} \Sigma^{(\Ai)}_{k}$; see Figure \ref{Airycontour}.

    \item[\rm (2)]  $\Phi^{(\Ai)}(z)$ satisfies the jump condition
      \begin{equation} \label{Airyjump}
        \Phi^{(\Ai)}_{+}(z)=\Phi^{(\Ai)}_{-}(z)
        \left\{
          \begin{array}{ll}
            \left(
              \begin{array}{cc}
                1 & 1  \\
                0 & 1
              \end{array}
            \right),  &  z\in\Sigma^{(\Ai)}_{1} ,  \\

            \left(
              \begin{array}{cc}
                1 & 0  \\
                1 & 1
              \end{array}
            \right),  &  z\in\Sigma^{(\Ai)}_{2}\cup \Sigma^{(\Ai)}_{4},  \\

            \left(
              \begin{array}{cc}
                0 & 1  \\
                -1 & 0
              \end{array}
            \right),  &  z\in\Sigma^{(\Ai)}_{3}.
          \end{array}
        \right.
      \end{equation}

    \item[\rm (3)]  As $z\to \infty$, we have
      \begin{equation}\label{Airyinfty}
        \Phi^{(\Ai)}(z) = z^{-\frac{1}{4}\sigma_{3}}G^{-1}\left(I+O\left(\frac{1}{z^{3/2}}\right)\right)e^{-\frac{2}{3}z^{3/2}\sigma_{3}},
      \end{equation}
      with the branches chosen such that $\arg z\in (-\pi,\pi)$.

  \end{itemize}
\end{rhp}

\subsection{$P_{34}$ parametrix}\label{P34parametrix}
The $P_{34}$ parametrix is defined by the following model RH problem (cf. \cite{IKO, WXZ}).
\begin{figure}[h]
  \centering
  \includegraphics[width=0.4\textwidth]{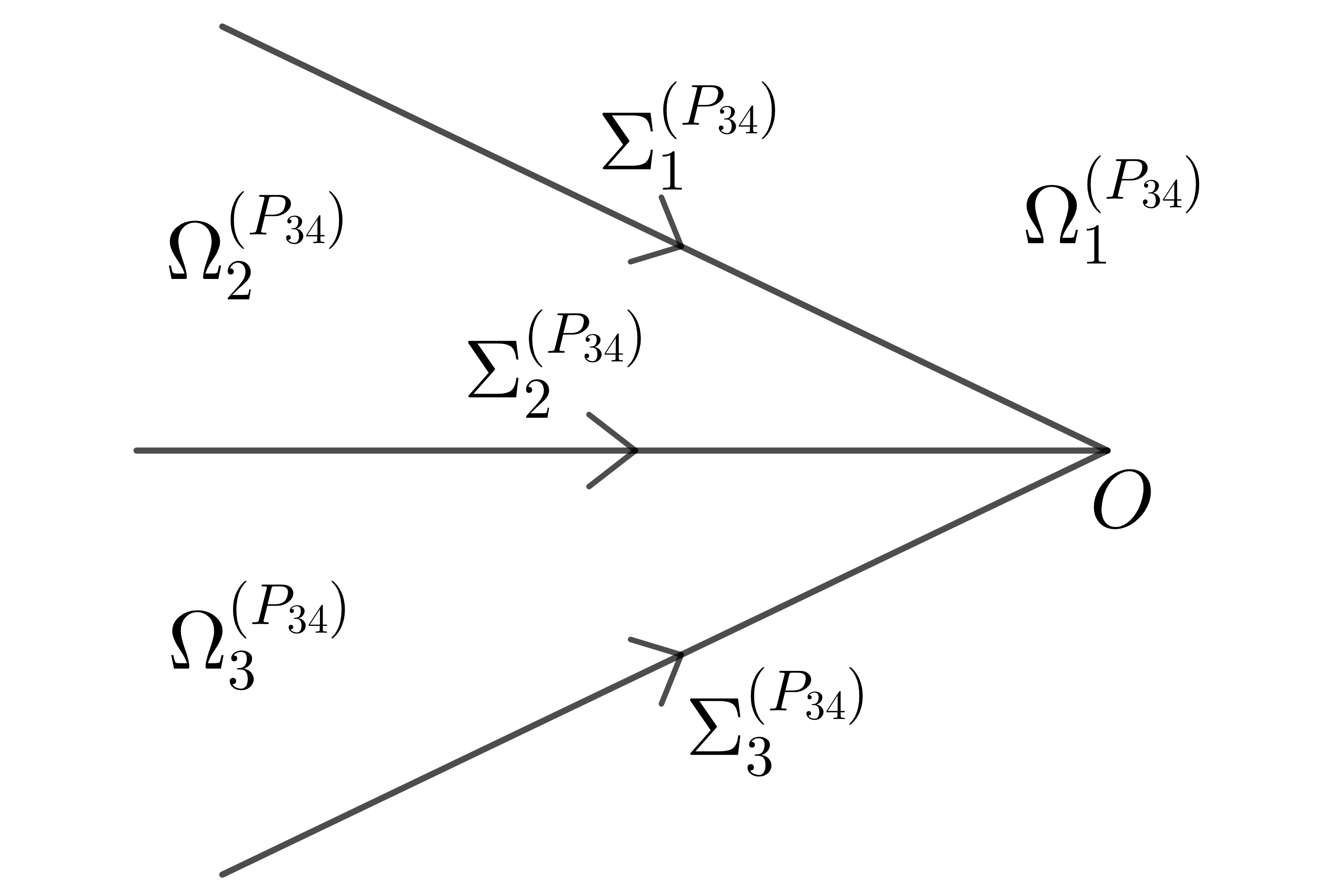}
  \caption{Jump contours and regions for $\Phi^{(P_{34})}$\label{P34contour}}
\end{figure}
\begin{rhp}\label{RHPP34}
  The function $\Phi^{(P_{34})}(z) = \Phi^{(P_{34})}(z,s)$ satisfies the following properties.
  \begin{itemize}
    \item[\rm (1)]  $\Phi^{(P_{34})}(z)$ is analytic in $\mathbb{C}\setminus \bigcup_{k=1}^{4} \Sigma^{(P_{34})}_{k}$; see Figure \ref{P34contour}.

    \item[\rm (2)]  $\Phi^{(P_{34})}(z)$ satisfies the jump condition
    \begin{equation}\label{P34jump}
      \Phi^{(P_{34})}_{+}(z) = \Phi^{(P_{34})}_{-}(z)
      \left\{
        \begin{array}{ll}
          \left(
            \begin{array}{cc}
              1 & 0  \\
              e^{i\pi \alpha} & 1
            \end{array}
          \right),  &  z\in \Sigma^{(P_{34})}_{1} ,  \\

          \left(
            \begin{array}{cc}
              0 & 1  \\
              -1 & 0
            \end{array}
          \right),  &  z\in \Sigma^{(P_{34})}_{2},  \\

          \left(
            \begin{array}{cc}
              1 &  0 \\
              e^{-i\pi \alpha} & 1
            \end{array}
          \right),  &  z\in \Sigma^{(P_{34})}_{3}.
        \end{array}
      \right.
    \end{equation}

    \item[\rm (3)]  As $z\to \infty$, we have
    \begin{equation}\label{P34infty}
      \Phi^{(P_{34})}(z) = \left(I+\frac{\Phi^{(P_{34})}_{1}(s)}{z}+O\left(\frac{1}{z^{2}}\right)\right)z^{-\frac{1}{4}\sigma_{3}}G^{-1}e^{-\frac{2}{3}(z+s)^{\frac{3}{2}}\sigma_{3}},
    \end{equation}
    with the branches chosen such that $\arg z\in (-\pi,\pi)$. Let
    \begin{equation}\label{P34cha}
      \sigma_{II}(s) = i(\Phi^{(P_{34})}_{1}(s))_{12}.
    \end{equation}
    Then $\sigma_{II}(s)$ satisfies the $\sigma$-form of the second Painlev\'e equation \eqref{P2sigmaeq}.
    Moreover, $q(s) = -\sigma_{II}'(s)$ satisfies the $P_{34}$ equation
    \begin{equation}
      q''=\frac{(q')^{2}}{2q}+4q^{2}+2sq-\frac{\alpha^{2}}{2q}.
    \end{equation}

    \item[\rm (4)] As $z\to 0$, we have
    \begin{equation}\label{P3401}
      \Phi^{(P_{34})}(z) = \Phi^{(P_{34})}_{0}(z)z^{\frac{\alpha}{2}\sigma_{3}}E_{j}, \,\,z\in\Omega^{(P_{34})}_{j},\quad if\,\, \alpha\notin \mathbb{N}_{0},\,\alpha>-1,
    \end{equation}
    \begin{equation}\label{P3402}
      \Phi^{(P_{34})}(z) = \Phi^{(P_{34})}_{0}(z)z^{\frac{\alpha}{2}\sigma_{3}}
      \left(
        \begin{array}{cc}
          1 & \frac{1}{2\pi i}e^{i\pi \alpha}\ln z \\
          0  & 1
        \end{array}
      \right)E_{j},\,\,z\in\Omega^{(P_{34})}_{j},\quad if\,\, \alpha\in \mathbb{N}_{0}.
    \end{equation}
    Here $\Phi^{(P_{34})}_{0}(z)$ is analytic at $z=0$, the multivalued functions take the principal branches, and $E_{j}$ is defined by
    \begin{equation}
      E_{2} = \left\{
        \begin{array}{lc}
          \left(
          \begin{array}{cc}
            -\frac{e^{-i\pi\alpha/2}}{2i\sin(\alpha\pi)}  &  \frac{e^{i\pi\alpha/2}}{2i\sin(\alpha\pi)}  \\
            -e^{i\pi\alpha/2}  &  e^{-i\pi\alpha/2}
          \end{array}
          \right),  &  \alpha\notin\mathbb{Z},  \\

          \left(
            \begin{array}{cc}
              1 & 0 \\
              -1 & 1
            \end{array}
          \right),  &  \alpha \,\, is \,\, an \,\, even \,\, number,  \\

          \left(
            \begin{array}{cc}
              0 & -1 \\
              1 & 1
            \end{array}
          \right),  &  \alpha \,\, is \,\, an \,\, odd \,\, number,
        \end{array}
      \right.
    \end{equation}
    \begin{equation}
      E_{1} = E_{2}
      \left(
        \begin{array}{cc}
          1 & 0\\
          e^{i\pi\alpha} & 1
        \end{array}
      \right),\quad
      E_{3} = E_{1}
      \left(
        \begin{array}{cc}
          1 & 0\\
          e^{-i\pi\alpha} & 1
        \end{array}
      \right).
    \end{equation}

  \end{itemize}
\end{rhp}

\begin{rem}
  For $\alpha>-1$ and $s\in \mathbb{R}$, there exists a unique solution to the above RH problem \cite{IKO, WXZ, XZ}, which implies that the solutions $\sigma_{II}(s)$ and $q(s)$ are analytic for $s\in\mathbb{R}$. Moreover, the solution $\sigma_{II}(s)$ satisfies the asymptotic behaviors \eqref{P2boundary1} and \eqref{P2boundary2} \cite{WXZ}.
\end{rem}

\subsection{$P_{3}$ parametrix}\label{P3parametrix}
The $P_{3}$ parametrix is defined by the following model RH problem (cf. \cite{CCF, XZ2}).
\begin{rhp}\label{P3RHP}
  The function $\Phi^{(P_{3})}(z) = \Phi^{(P_{3})}(z,s)$ satisfies the following properties.
  \begin{itemize}
    \item[\rm (1)] $\Phi^{(P_{3})}(z)$ is analytic in $\mathbb{C}\setminus (0,+\infty)$.

    \item[\rm (2)] $\Phi^{(P_{3})}(z)$ satisfies the jump condition
    \begin{equation}\label{P3jump}
      \Phi^{(P_{3})}_{+}(z) = \Phi^{(P_{3})}_{-}(z)
      \left\{
      \begin{array}{ll}
        \left(
        \begin{array}{cc}
          e^{-i\pi\alpha}  & 0 \\
          0  &  e^{i\pi\alpha}
        \end{array}
        \right),  &  z\in(0,1),  \\

        \left(
        \begin{array}{cc}
          e^{-i\pi\alpha}  &  1  \\
          0  &  e^{i\pi\alpha}
        \end{array}
        \right),  &  z\in(1,+\infty).
      \end{array}
      \right.
    \end{equation}

    \item[\rm (3)] As $z\to \infty$, we have
    \begin{equation}\label{P3infinity}
      \Phi^{(P_{3})}(z) = \left(I+\frac{\Phi^{(P_{3})}_{1}(s)}{z}+O\left(\frac{1}{z^{2}}\right)\right)z^{-\frac{1}{4}\sigma_{3}}Ge^{-i\sqrt{s}\sqrt{z}\sigma_{3}},
    \end{equation}
    where $\arg z\in (0,2\pi)$. Let
    \begin{equation}\label{P3RHcha}
      \sigma_{III}(s) = -\frac{1}{2}\sqrt{s}(\Phi^{(P_{3})}_{1}(s))_{12}+\frac{4\alpha^{2}-1}{16}.
    \end{equation}
    Then $\sigma_{III}(s)$ satisfies the $\sigma$-form of the third Painlev\'e equation \eqref{P3sigmaeq} with the boundary condition \eqref{P3boundary1} and \eqref{P3boundary2}.

    \item[\rm (4)] As $z\to 0$, we have
    \begin{equation}\label{E0}
      \Phi^{(P_{3})}(z,s) = E_{0}(z,s)z^{\frac{\alpha}{2}\sigma_{3}},
    \end{equation}
    where $E_{0}(z,s)$ is analytic near $z=0$, and $\arg z\in(0,2\pi)$.

    \item[\rm (5)] As $z\to 1$, we have
    \begin{equation}\label{E1}
      \Phi^{(P_{3})}(z) = E_{1}(z,s)\left(
        \begin{array}{cc}
          1  &  -\frac{1}{2\pi i}\ln (z-1)  \\
          0  &  1
        \end{array}
      \right)e^{\mp \frac{1}{2}i\pi \alpha\sigma_{3}}, \quad \pm\Im z>0,
    \end{equation}
    where $E_{1}(z,s)$ is analytic near $z=1$, and $\arg (z-1)\in(0,2\pi)$.

  \end{itemize}
\end{rhp}

\begin{rem}
  For $\alpha>-1$ and $s\in (0,+\infty)$, there exists a unique solution to the above RH problem \cite{CCF, XZ2}, which implies that $\sigma_{III}(s)$ is analytic for $s\in(0,+\infty)$.
\end{rem}

\end{appendices}

\end{document}